\RequirePackage{fix-cm}
\documentclass[10pt,letterpaper]{article}
\usepackage{lmodern}
\usepackage[margin=1in]{geometry}
\usepackage[T1]{fontenc}
\usepackage{microtype}
\usepackage{amsmath,amssymb,amsthm,mathtools}
\let\originalcap\cap
\let\originalcup\cup
\let\cap\originalcap
\let\cup\originalcup
\usepackage[numbers,sort&compress]{natbib}
\usepackage[svgnames, dvipsnames]{xcolor}
\definecolor{referenceblue}{HTML}{143D73}
\usepackage{hyperref}
\newcommand{\inst}[1]{\texorpdfstring{\textsuperscript{#1}}{}}
\newcommand{\paperauthors}{Matthew Ding\inst{1}, Fangqi Dong\inst{2},
  Qipeng Liu\inst{3}, Kewen Wu\inst{4}, Tzu-Yi Yang\inst{4}, Mark Zhandry\inst{1}}
\hypersetup{
  pdftitle={Fast Quantum Algorithms for Collision Finding Require Exponential Memory},
  pdfauthor={\paperauthors},
  colorlinks=true,
  linkcolor=referenceblue,
  citecolor=referenceblue,
  urlcolor=black
}
\usepackage{macros}

\allowdisplaybreaks[2]
\usepackage{authblk}

\title{Fast Quantum Algorithms for Collision Finding\\ Require Exponential Memory}

\author{\paperauthors}
\affil{\inst{1}Stanford University \quad \inst{2}Princeton University \quad
       \inst{3}UC San Diego \quad \inst{4}Caltech}
\date{December 22, 2026}

\begin{document}
\maketitle

\begin{abstract}
We prove that any quantum algorithm making $T$ queries to a uniformly random function $H:[N]\to[N]$ and using $S$ qubits of workspace finds a collision with probability at most $\mathcal{O}(T^{5/2}S/N)$.
From a standard reduction, this also gives a quantum time-space lower bound of $T^{5/2}S=\Omega(M^2)$ for solving the element distinctness search problem with constant probability on functions $f:[M]\rightarrow[M^2]$.
Our work gives the first improvements in the space-bounded setting over the query-only lower bounds of $T=\Omega(N^{1/3})$ and $T=\Omega(M^{2/3})$, respectively, and the first time-space lower bounds against general quantum attacks for a natural short-output problem.
\end{abstract}

\section{Introduction}\label{sec:intro}
Finding collisions in a hash function $\Hm:[M]\rightarrow[N]$ is a fundamental task in cryptography and complexity theory.
Classically, this problem is well-understood: the standard birthday attack finds collisions by making $T=\Os(N^{1/2})$ queries to $\Hm$, and this is optimal if $\Hm$ is modeled as a random oracle.
While the naive attack also requires $S=\widetilde{\Omega}(N^{1/2})$ bits of space\footnote{$\widetilde{\Os}$ and $\widetilde{\Omega}$ hide polylogarithmic factors.}, it can be compressed to $S=\Os(\log N)$ using the clever Pollard's rho technique~\cite{pollard,vow}.

In the quantum setting, the query complexity of finding collisions is also well-understood: Brassard, H{\o}yer, and Tapp~\cite{bht} (henceforth BHT) show that $\Os(N^{1/3})$ quantum queries suffice to find collisions, and this was shown to be optimal~\cite{aaronsonshi,zhandry}.\footnote{\cite{aaronsonshi} proved a tight lower bound for 2-to-1 functions while~\cite{zhandry} extended the lower bound to uniformly random functions; the BHT algorithm applies in both settings.} 
However, in order to achieve the optimal query complexity, BHT also requires space $S=\widetilde{\Omega}(N^{1/3})$.
BHT can be adapted to the lower-space setting at the cost of additional queries, resulting in a general tradeoff $T^2S=\widetilde{\Os}(N)$.
Even after almost thirty years, this remains the best known quantum algorithm for collision finding.
In particular, classical space-saving tricks such as Pollard's rho do not seem compatible with known quantum algorithms.
On the other hand, there have also been no non-trivial unrestricted quantum time-space lower bounds.

\subsection{Our results}
In this work, we give the first general quantum time-space tradeoff for collision finding that goes beyond the query-only lower bound.

\begin{theorem}[Quantum time-space tradeoff for collision finding]\label{thm:main}
    Let \(M\geq N\ge 2\) and \(\Hm:[M]\to[N]\) be a uniformly random function.
    There exists an absolute constant $C>0$ such that the following holds: For any quantum algorithm (which can potentially measure and discard registers) that makes \(T\ge 1\) queries to \(\Hm\), uses at most \(S\geq \log M\) qubits of space, and outputs distinct \(i,j\in[M]\) where \(\Hm(i)=\Hm(j)\) with probability $p$ over $\Hm$ and the algorithm, we have
    \begin{equation}\label{eq:bound}
        p\le \frac{CT^{5/2}S}{N}.
    \end{equation}
\end{theorem}
In this paper we do not keep track of the explicit constant $C$; however, we provide an alternative Lean formalization of a proof which achieves the constant $C=128$ (see \cref{sec:conclusion}).

\begin{figure}[t]
    \centering
    \includegraphics[width=0.7\linewidth]{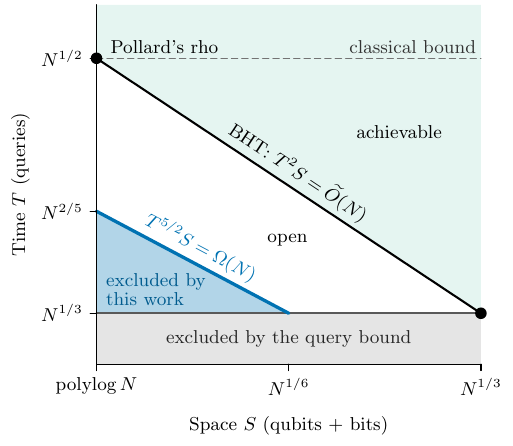}
    \caption{Time–space tradeoffs for finding a collision in a random function $\mathbf{H}:[N] \rightarrow [N]$, on logarithmic axes and up to polylogarithmic factors.
    \underline{Black line}: the BHT quantum attack, which is conjectured to be optimal. \underline{Dashed line}: Pollard's rho classical attack~\cite{pollard}. \underline{Grey region}: excluded by the query bound $T = \Omega(N^{1/3})$~\cite{aaronsonshi,zhandry}. \underline{Blue region}: excluded by \cref{thm:main} in this work. \underline{Green region}: achievable by quantum algorithms (e.g., BHT).} 
    \label{fig:tradeoff_plot}
\end{figure}

At the two endpoints of the tradeoff, \cref{thm:main} implies:
\begin{enumerate}
    \item Achieving the optimal $T=\Os(N^{1/3})$ query complexity requires at least $S=\Omega(N^{1/6})$ space.
    \item Achieving the optimal $S\leq N^{o(1)}$ space complexity requires at least $T\geq N^{2/5-o(1)}$ queries.
\end{enumerate}
These rule out a quantum algorithm simultaneously achieving the optimal query and space complexity as Pollard's rho~\cite{pollard} does in the classical setting. See \cref{fig:tradeoff_plot} for a comparison between our lower bound and existing upper bounds.

\begin{remark}\label[remark]{rmk:computation-model}
    Our proof actually establishes a more general result. Consider a computation model in which a \(T\)-query computation is partitioned into consecutive blocks of \(b\) queries each (with the last block possibly shorter). 
    Each block may use unbounded workspace, with only the restriction that at most \(S\geq \log M\) qubits are passed from one block to the next. 
    Our proof shows that even in this model, which is more general than an $S$-qubit $T$-query algorithm, the success probability is still bounded as
    \begin{equation}
        p\le\Os\left(\frac{T^2S}{N}\left(b+\frac{T}{b}\right)\right).
    \end{equation}
    Taking $b=\lceil \sqrt{T}\rceil$ immediately recovers \cref{thm:main}, since every $S$-qubit algorithm satisfies the above space restriction for any choice of $b$.
\end{remark}

Additionally, given a standard reduction~\cite{aaronsonshi} credited to Andrew Yao, \cref{thm:main} also implies an improved time-space lower bound for element distinctness:
\begin{corollary}[Quantum time-space lower bound for element distinctness]\label{cor:element-distinctness}
Let \(M\ge 2\) and \(N\ge M^2\).
There exists an absolute constant $C>0$ such that any quantum algorithm using \(T\ge 1\) queries and \(S\geq \log M\) qubits of space that outputs a collision with probability $p$ on every non-injective function \(f:[M]\to[N]\) satisfies
\[
    p\leq \frac{CT^{5/2}S}{M^2}.
\]
\end{corollary}

\subsection{Related work}

The quantum time-space cost of finding collisions was listed as one of twelve important open problems in quantum query complexity by Aaronson~\cite{aaronsonopen}, and is the only one that remains open.
Finding collisions is a common subroutine in many algorithms;
for example, lattice sieving algorithms often need to find many collisions.
It is also one of the fundamental problems in the quantum query model.
The original $\Omega(N^{1/3})$ lower bound was one of the early applications of the quantum polynomial method~\cite{beals}; it was also reproved using the compressed oracle method as one of its first applications~\cite{zhandryrecord}.
Collision finding was also the first problem demonstrating \emph{limitations} of quantum lower bound techniques, as its lower bound cannot be proved using the (positive weights) adversary method~\cite{aaronson2003}.

\paragraph{Quantum space lower bounds.}
Incorporating space into quantum query bounds has been notoriously difficult.
Most known results fall into the following three restricted types:
\begin{itemize}
    \item Large-output problems~\cite{klauck2007quantum,hm,beam2026matrix}.
    The output size of these problems is typically polynomially related to the size of the oracle's whole truth table and is often much larger than the target space lower bound.
    This means any attack must produce its output sequentially as computation proceeds.
    Note that collision finding does not fall in this category as it has extremely short output: a collision is specified by just two inputs described by $2\log_2 M$ bits, compared to the enormous truth table for $\Hm$ of $M\log_2 N$ bits.
    \item Advice settings~\cite{chung2020function,liuadvice,dong2024tight}, where oracle-dependent advice is produced during a preprocessing stage. 
    This setting allows unrestricted ``online'' storage when running the actual algorithm.
    Solving (unsalted) collision finding is trivial with preprocessing since the collision can simply be stored in the advice.
    \item Restricted lower bounds for subclasses of algorithms. For example, Magniez and Zur~\cite{mz} proved an optimal quantum time-space lower bound of $T^2 S=\widetilde{\Omega}(N)$ for collision finding, but only for algorithms satisfying a \emph{label symmetry} property. 
    While label symmetry captures many algorithms such as BHT and quantum walks, Ding and Zhandry~\cite{dz} point out that Pollard's rho algorithm is \emph{not} label-symmetric; moreover, they show a classical time-space lower bound of $TS=\widetilde{\Omega}(N)$ for label-symmetric algorithms, which is significantly worse than Pollard's rho. 
    Thus, label symmetry fails to capture important families of algorithms, and gives lower bounds that do not necessarily hold for general algorithms.
\end{itemize}

Unfortunately, the techniques for bounding online space of short-output problems are severely limited.
Very recently, \cite{hhl,gjx} gave time-space lower bounds for short-output problems which are arguably contrived as they were devised specifically to enable their results.
To the best of our knowledge, our result is the first time-space lower bound against general quantum algorithms for a ``natural'' short-output problem.

\paragraph{Implications for cryptography.}
Collision finding is fundamental to cryptography, and the complexity of finding collisions guides many parameter choices such as the output lengths of cryptographic hash functions.
The BHT algorithm has been used as a conservative benchmark for choosing parameter lengths.
Classically secure hash functions are often chosen to have $256$-bit outputs; the birthday attack therefore takes $2^{128}$ time, which corresponds to 128-bit security under the typical assumption that the birthday attack is optimal.
The conservative BHT benchmark would suggest that 384-bit outputs are necessary for the same security level against quantum attacks.
However, due to the space complexity of BHT, many treat the BHT benchmark as overly conservative~\cite{Grover2004collision,Bernstein2009Cost}, and instead advocate for more aggressive parameters yielding better efficiency.
On the other hand, there was previously no formal justification for the necessary space cost of BHT.
A hypothetical improvement in the space complexity of BHT would require revisiting these more aggressive parameters.

Our lower bound gives the first formal evidence suggesting the BHT benchmark may indeed be overly conservative.
For a concrete example, given a $T=2^{128}$ query algorithm with success probability $p\geq 1/2$ making queries to a $\log_2 N=384$-bit hash, using explicit constant $C=128$ in \cref{thm:main} implies that $S\geq 2^{56}$, which in some scenarios is prohibitively large.

Our results do not completely match the BHT attack, and any further improvements would justify even more aggressive parameter settings.
They also lie within the random oracle model~\cite{br,bdflsz}, and do not rule out algorithms exploiting the underlying structure of the hash functions.

\subsection{Proof outline}
For simplicity, we take $M=N$ throughout. Let $\Hm:[N]\to[N]$ be a uniformly random function.

\paragraph{Measuring progress via second-order differences.}
We begin by asking how the state of the computation changes when we plant a collision. 
This was first proposed by Ambainis, Kokainis, and Vihrovs~\cite{akv} to give a remarkably simple proof of the element distinctness query lower bound.
Write $|\psi(\Hm)\rangle$ for the state after $t$ queries, including a purification of any discarded registers.
Let $\Delta_i^y$ denote the change in a function of $\Hm$ when we replace $\Hm(i)$ by $y$.
For distinct inputs $i,j\in [N]$, we isolate the effect of planting the same $y$ at both inputs by taking the \emph{second-order difference} $\Delta_{ij}^y=\Delta_i^y\Delta_j^y$:
\[
 (\Delta^y_{ij}|\psi\rangle)(\Hm)
 = |\psi(\Hm^{(i,y),(j,y)})\rangle-|\psi(\Hm^{(i,y)})\rangle
   -|\psi(\Hm^{(j,y)})\rangle+|\psi(\Hm)\rangle .
\]

We then define a progress measure
\[
 \mathcal D(|\psi\rangle)
 :=\sum_{i\ne j}\mathbb E_{\Hm,y}\big\|(\Delta^y_{ij}|\psi\rangle)(\Hm)\big\|^2.
\]
Intuitively, $\mathcal D$ bounds the expected number of collisions an algorithm with memory state $|\psi(\Hm)\rangle$ can produce.
This can be made precise in Zhandry's compressed oracle~\cite{zhandryrecord} framework, in which the purified oracle register is compressed into a superposition over databases $D$.
If we let $\Cs(D)$ denote the number of entry pairs in $D$ with the same output value, then we show in \cref{sec:count} that
\[
 \mathcal D(|\psi\rangle)
 =2N\cdot\E[\Cs(D)]+3\,\E\left[|D|^2-|D|\right] \approx 2N\cdot\E[\Cs(D)],
\]
where the expectations are over measuring $D$, whose number of entries $|D|$ is at most the number of queries $t$ made so far~\cite{zhandryrecord}.
$\sqrt{\mathcal D}$ starts at zero, since $\ket{\psi(\Hm)}$ does not depend on $\Hm$ initially, and at the end $\sqrt{Np}\le 3+\sqrt{\mathcal D}$ (\cref{lem:collision}).

At this point one could recover Zhandry's proof of the (space-agnostic) collision query lower bound. Each query can only increase $\sqrt{\mathcal{D}}$ by $\Os(\sqrt{t})$ since it contributes $\Os(1)$ for each of the $|D|\le t$ database entries in an orthogonal fashion.
Summing over $T$ queries gives $\sqrt{\mathcal{D}}\leq \Os(T\cdot\sqrt{T})$, yielding the usual bound $p=\Os(T^3/N)$.
Our goal is to get a tighter bound by incorporating the adversary's space.

\paragraph{The obstacle to a per-query bound.}
If we could replace $\sqrt t$ by $\sqrt S$ in the per-query bound above, this would give the conjectured $p=\Os(T^2S/N)$, matching BHT up to logarithmic factors.
Unfortunately, this is impossible: the database $D$ can keep values the algorithm has forgotten, and can be large even when the adversary's space is small~\cite{dz}. 
For example, consider running BHT, but then immediately before some query we discard all the space except the query register.
The progress measure does not know that this space was discarded, and hence $\sqrt{\mathcal{D}}$ still increases by $\Omega(\sqrt{t})$.
This does not contradict our ultimate goal, since BHT needed large space up until the discard; however, it shows that our arguments need a more global view of the algorithm's space.

\paragraph{From space to advice.}
Our next ingredient is to use the time-segmentation method to turn online space into advice~\cite{BorodinCook1982,klauck2007quantum,hm}.
We divide the computation into blocks of $b$ queries.
At the beginning of each block, we treat the current state of the algorithm as $S$ qubits of advice about $\Hm$, and then treat the following block of $b$ queries as a space-unbounded algorithm using that advice.
This allows us to leverage the better-studied advice setting for quantum query complexity~\cite{chung2020function,liuadvice}.

A key difference from~\cite{klauck2007quantum,hm}, however, is that our problem has short outputs.
For large-output problems, the typical approach is to discard the memory at the cut and guess it again, losing a factor of $2^S$. This is offset by the exponentially small probability of producing the very large output.
For a single collision, we cannot afford this loss.
Moreover, arbitrary advice of just $\Os(\log N)$ bits can specify the answer!
Instead of discarding the advice directly, we keep it, and bound the \emph{increase} in the progress measure.
If a block simply outputs a collision stored in its advice, the earlier blocks have already paid for it.
We still implicitly guess the advice later in the proof, but a higher-moment argument allows us to amortize the loss.
We emphasize that, within a block, there is no space constraint: space is only used to bound the advice between blocks.

\paragraph{How one block makes progress.}
Write $|\psi\rangle=|\psi_{k-1}\rangle$ for the state after $t=(k-1)\cdot b$ queries and $V=V_k$ for the next block of $b$ queries.
Both depend on $\Hm$, so each difference in $\Delta_{ij}^y=\Delta_i^y\Delta_j^y$ acts on either or both factors. The Leibniz rule (\cref{lem:app-leibniz}) for differences gives
\[
 \Delta_{ij}^y(V|\psi\rangle)
 =\underbrace{V(\Hm^{(i,y),(j,y)})\cdot \Delta_{ij}^y|\psi\rangle}_{\text{both from earlier blocks}}
 +\underbrace{(\Delta_{ij}^y V)\cdot |\psi\rangle}_{\substack{\text{both on}\\\text{current block}}}
 +\underbrace{(\Delta_i^y V)(\Hm^{(j,y)})\cdot\Delta_j^y|\psi\rangle
             }_{\substack{\text{$i$ current}\\\text{$j$ earlier}}}+\underbrace{(\Delta_j^y V)(\Hm^{(i,y)})\cdot\Delta_i^y|\psi\rangle
             }_{\substack{\text{$j$ current}\\\text{$i$ earlier}}}.
\]
The first term has the same norm as $\Delta_{ij}^y \ket \psi$, since $V$ is an isometry for every oracle.
As in the definition of $\mathcal D$, take the expected squared norm and sum over $i\ne j$; denote the result by $\mathcal W$ for the second term, and by $\mathcal X$ for each of the last two, which agree by symmetry.
The triangle inequality gives
\[
 \sqrt{\mathcal D(V|\psi\rangle)}-\sqrt{\mathcal D(|\psi\rangle)}
 \le \sqrt{\mathcal W}+2\sqrt{\mathcal X}.
\]
We bound $\mathcal W$ for arbitrary $S$-qubit advice; only the bound on $\mathcal X$ uses the query count $t$ of the prefix.%
\footnote{In the compressed oracle picture, consider a pair of inputs that both record $y$ after the block. \cref{sec:pair-transitions} connects $\mathcal W$ and $\mathcal X$ to the cases where neither or exactly one of them already recorded $y$ at the cut.}

\paragraph{Case 1: Both differences within a block (\cref{sec:within}).}
In $(\Delta_{ij}^y V)(\Hm)\cdot|\psi(\Hm)\rangle$ we run the block on four different oracles with the \emph{same} incoming state.
For an incoming state independent of $\Hm$, the usual query bound gives $\mathcal W=\Os(b^3)$.
We show that choosing the state as a function of $\Hm$ costs at most a factor $\Os(S)$.

We first bound the effect of advice of low degree.
Write $g=\sum_A g_A$ for the orthogonal decomposition of an incoming vector $g(\Hm)$ (\cref*{subsec:degree}).
This is analogous to the Boolean Fourier decomposition: each $g_A$ depends only on the values of $\Hm$ on $A$ and has mean zero when averaged over any one of these values, and $g$ has degree at most $a$ if $|A|\le a$ for all its components.
Resampling one input at a time then gives
\[
 \sum_i\mathbb E_{\Hm,y}\|(\Delta_i^y g)(\Hm)\|^2
 =2\sum_A |A|\,\|g_A\|_{L^2}^2\le 2a\|g\|_{L^2}^2,
 \quad\text{where}\quad \|g\|_{L^2}:=\left(\mathbb E_\Hm\|g(\Hm)\|^2\right)^{1/2}.
\]
Applying this to the partial blocks and the second-order product rule one query at a time gives $\mathcal W(V,g)=\Os(b^2(a+b))\|g\|_{L^2}^2$ (\cref{lem:degree}).

Taking $a=t$ would lose all dependence on the space.
The crucial observation is that the best advice may have high degree, but the quadratic form it maximizes has degree at most $2b$.
Following the operator norm argument of~\cite{hjl,dong2026preprocessing}, we write
\[
 A(\Hm)=\frac{1}{4b^2}\sum_{i\ne j}\mathbb E_y
       \big|(\Delta_{ij}^y V)(\Hm)\big|^2,\qquad
 \mathcal W(V,g)=4b^2\mathbb E_\Hm\langle g(\Hm),A(\Hm)g(\Hm)\rangle ,
\]
where $|B|^2=B^*B$ and $A$ acts on the advice register of dimension $d\le 2^S$.
For each $\Hm$, a top eigenvector of $A(\Hm)$ is the best choice of advice, so $\mathcal W\le 4b^2\mathbb E_\Hm\|A(\Hm)\|_{\mathrm{op}}$.
We bound the top eigenvalue by a high trace moment: $A^m$ applied to a constant vector only involves degrees up to $2bm$, so the low-degree bound gives $\E_\Hm\operatorname{Tr}(A^{2m})\le d\cdot\Os(bm)^{2m}$, and $m=\Theta(S)$ makes $d^{1/(2m)}$ constant.
Thus $\mathcal W=\Os(b^3S)$, the same bound we get for advice of degree $\Os(bS)$.

\paragraph{Case 2: Differences in separate blocks (\cref{sec:cut}).}
It remains to show (\cref{lem:across}) that
\[
 \mathcal X(V,\psi)
 =\sum_{i\ne j}\E_{\Hm,y}
 \Bigl\|
    \underbrace{(\Delta_i^y V)(\Hm^{(j,y)})}_{\text{block difference at }i}
    \cdot
    \underbrace{(\Delta_j^y\ket{\psi})(\Hm)}_{\text{prefix difference at }j}
 \Bigr\|^2
 =\Os(b^3S+bSt).
\]
Summed over $i$, the squared norms of the block's \emph{responses} to replacing $\Hm(i)$ by $y$ form a quantum analogue of Boolean sensitivity, which the standard hybrid argument bounds by $4b^2$ for a block of $b$ queries.
Since the degree argument above bounds the total expected squared norm of the prefix differences by $2t$, this gives $\mathcal X\le 8b^2t$, letting the block respond fully to every value the prefix saw.
Averaging over $y$ alone does not help, since $y$ also enters $\Delta_j^y\ket\psi$: as in BHT, the advice could tell the block which values to search for.
Still, with only $S$ qubits of advice, the block should not respond strongly to too many such values at once.

We first delete the branches that query $j$ again, since they could learn $y$ directly, and call the resulting block $V^{\neg j}$; this costs $\Os(b^3S)$ by the within-block argument (\cref{lem:revisit}).
To test the advice against many values at once, we then use \emph{random puncturing} (\cref{sec:response}), inspired by lower bounds for function inversion with advice~\cite{dtt,nabt}: hiding each input independently with probability $\delta=1/(4b)$, we construct a single block $W_\Us$ that ignores the hidden set $\Us$ and, conditioned on $j\in\Us$, recovers $V^{\neg j}$ on average up to a constant factor (\cref{lem:common-block}).
Its \emph{response operators} $\Rs_y=\tfrac{1}{4b^2}\sum_i|(\Delta_i^yW_\Us)(\Hm)|^2\preceq I$ depend only on $\Us$ and the oracle outside $\Us$, so they form one family of tests on the advice; in BHT's membership test, $\Rs_y$ detects the values stored in the table.
Paying $1/\delta$ for hiding $j$ gives $\mathcal X=\Os(b^3S+b^2J/\delta)$, where $J=\E_{\Us,\Hm,y}\left[\sum_{j\in\Us}(\eta_j^y)^*\cdot \Rs_y\cdot \eta_j^y\right]$ with $\eta_j^y=(\Delta_j^y\ket\psi)(\Hm)$ is the expected total response.

Crucially, all these tests act on the same $S$-qubit memory state, so we bound $J$ by a potential, inspired by matrix multiplicative weights~\cite{arorakale}, which starts at $\ln d=\Os(S)$.
Following Ahlswede and Winter~\cite{aw}, the Golden--Thompson inequality~\cite{golden,thompson} bounds the increase from recording one more input $j$ by the block's response to $\Hm(j)$ on a memory state determined by the \emph{other} recorded values, hence by its response to a \emph{new} uniform value.
Only queries to hidden inputs increase the potential, so $J\le 2\ln d+\Os(\E[q_\Us\beta])$ (\cref{lem:total-response}), where $q_\Us$ is the prefix's query weight on $\Us$, with $\E q_\Us\le\delta t$, and $\beta$ is the worst-case root mean square response to a new value.
Finally, just as total influence is the derivative of noise sensitivity at zero noise~\cite[Chapter~2]{ODonnell14}, $\beta$ is bounded by initial derivatives of a noisy block that resamples the revealed oracle entries; since the query structure controls the higher derivatives, Markov's polynomial inequality~\cite{markov} applied to a low-degree Taylor approximation gives $\beta=\Os(S/b)$ with high probability (\cref{lem:moment}).

\paragraph{Completing the proof.}
Combining the estimates and accounting for the exceptional event gives $J=\Os(S+\delta tS/b)$.
Consequently,
\[
    \mathcal X
    =\Os\left(b^3S+\frac{b^2}{\delta}
    \left(S+\delta t\,\frac Sb\right)\right)
    =\Os(b^3S+bSt).
\]
Thus each block increases $\sqrt{\mathcal D}$ by at most $\Os(b\sqrt{S(b+t/b)})$.
Summing over blocks gives $\sqrt{Np}\le 3+\Os(T\sqrt{S(b+T/b)})$, and taking $b=\Theta(\sqrt T)$ balances the two terms and yields $p=\Os(T^{5/2}S/N)$.

\section{Preliminaries}\label{sec:prelim}
Throughout the paper, \(N\ge 2\) is an integer and \([N]:=\{0,\ldots,N-1\}\). 
We use $C$ to denote a positive value throughout, which may change between usages but always refers to some absolute constant.
Let \(\Omega:=[N]^{M}\) denote the set of all oracles $\Hm:[M]\to[N]$. 
We refer to each such map $\Hm$ as an \emph{oracle}, denoted by a boldface letter, and reserve the term \emph{function} for a map defined on the space of oracles $\Omega$.

\step{Functions on oracles} Usually, we use $g$ to denote a state-, vector-, or matrix-valued function on $\Omega$.
In particular, we write $\ket{\psi}$ for a (normalized) quantum state vector, $v$ or $\psi$ for a vector-valued function, and $V$ for a matrix-valued function. 
We use the ket notation only for normalized states. We distinguish a function from its evaluation at a particular oracle $\Hm\in\Omega$. 
For example, we write $V(\Hm)$, $v(\Hm)$ and $\ket{\psi}(\Hm)=\ket{\psi(\Hm)}$.

To be clear, we sometimes use $\cdot$ to denote matrix--matrix and matrix--vector multiplication, extended pointwise to functions. For instance, $(V\cdot\ket{\psi})(\Hm) = V(\Hm)\cdot\ket{\psi(\Hm)}$.

\step{Restrictions of oracles}
For $\Us\subseteq[M]$, write $\Us^c:=[M]\setminus \Us$ and denote by $\Hm_{\Us}:=\Hm|_{\Us}$ the restriction of $\Hm$ to $\Us$.
We say that a function $g$ does not depend on $\Hm_{\Us}$ if $g(\Hm)=g(\Hm')$ whenever $\Hm_{\Us^c}=\Hm'_{\Us^c}$.

\step{Matrices and norms}
For a matrix $B$, let $B^*$ denote its adjoint and write $|B|^2:=B^*\cdot B$. 
For Hermitian matrices $A$ and $B$, we write $A\preceq B$ if $B-A$ is positive semidefinite. 
A linear map $B$ is a \emph{contraction} if $\|B\|_{\rm op}\le 1$, and an \emph{isometry} if $|B|^2=B^*\cdot B=I$.

We use $\|\cdot\|$ for the Euclidean norm of a vector and $\|\cdot\|_{\rm op}$ for the operator norm of a matrix. 
For a vector-valued function $g$ on $\Omega$, define
\[
  \|g\|_{L^2}^2:=\E_{\Hm}\|g(\Hm)\|^2,
  \qquad
  \langle f,g\rangle_{L^2}
  :=\E_{\Hm}\langle f(\Hm),g(\Hm)\rangle.
\]

\subsection{Quantum query model}\label{sec:model}
In the \emph{random oracle model}~\cite{br}, an algorithm is given access to a uniformly random $\Hm$ sampled from $\Omega$. 
The \emph{quantum random oracle model}~\cite{bdflsz} extends this to quantum algorithms which can query the oracle in superposition.

\begin{definition}[Query algorithm]\label[definition]{def:query-algorithm}
A \emph{query algorithm} starts in the state $\ket{0^S}$ and accesses \(\Hm\) only through the standard quantum random oracle query
\[
    O_{\Hm}\ket{i,s}=\ket{i,s\oplus \Hm(i)} ,
\]
where the \emph{input register} holds \(i\in[M]\), the \emph{output register} holds \(s\in\{0,1\}^{\lceil\log_2 N\rceil}\), and \(\oplus\) denotes bitwise XOR.
The algorithm makes \(T\ge 1\) queries, and its \emph{space} \(S\) counts all bits and qubits accessible to it at any time, including the query registers. 
We can assume without loss of generality that the algorithm uses exactly $S$ qubits at all times.
\end{definition}

In particular, the input register requires \(S\ge\lceil\log_2 M\rceil\).
To consider arbitrary computations and measurements between queries, the adversary is allowed to apply arbitrary quantum channels on their registers. 
To analyze this, we purify the computation and we move discarded systems into environment registers on which all later operations act as the identity.

\begin{figure}[t]
    \centering
    \includegraphics[width=0.9\linewidth]{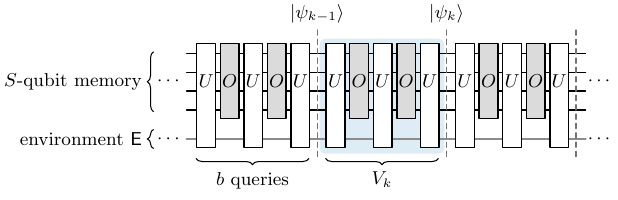}
    \caption{Partitioning the circuit into blocks. The fixed maps $U$ are isometries that may move discarded qubits into the environment register $\mathsf E$; later operations act as the identity on those qubits. The queries $O$ act only on the $S$ accessible qubits.}
    \label{fig:circuit_blocks}
\end{figure}

\begin{definition}[Blocks]\label[definition]{def:blocks}
    Fix an integer \(1\le b\le T\) and divide the computation into \(L:= \lceil T/b\rceil\) consecutive blocks.
    Each block contains exactly \(b\) queries (except possibly the final block which may have fewer).
    The \(k\)-th block is given by
    \[
       V_k(\Hm)=U_{k,m}O_\Hm\cdots U_{k,1}O_\Hm U_{k,0},\qquad m\leq b.
    \]
    Let \(\ket{\psi_0}\) be the initial state, independent of \(\Hm\), and let \(\ket{\psi_k(\Hm)}\) be the joint state of the algorithm and environment after block \(k\), so that
    \[
       \ket{\psi_k(\Hm)}=(V_k(\Hm)\otimes I_{\mathsf E_{k-1}})\ket{\psi_{k-1}(\Hm)},
       \qquad 1\le k\le L ,
    \]
    where \(\mathsf E_{k-1}\) contains all systems discarded before block \(k\) (see also \cref{fig:circuit_blocks}).
\end{definition}

The map \(V_k(\Hm)\) is an isometry from the accessible register at the start of the block to the accessible register at the end together with the systems discarded during the block.
For convenience, we omit the identity on the environment registers below, even when they are entangled with the accessible register.
We write \(\ket{\psi_k}\) for the function \(\Hm\mapsto\ket{\psi_k(\Hm)}\), with \(\ket{\psi_0(\Hm)}=\ket{\psi_0}\).

\subsection{Reprogramming, differences, and deletions}\label{subsec:reprogram}
A block can be written as a sum over the addresses that its queries may use.
This is a version of Feynman's sum over histories that records only the content of the input register at each query.

For \(x\in[M]\), let \(P_x\) be the orthogonal projection onto the subspace in which the input register holds \(x\), that is, \(\ket{x}\!\bra{x}\) on the input register tensored with the identity elsewhere.
For \(A\subseteq[M]\) denote \(P_A=\sum_{x\in A}P_x\).
The \(P_x\) are mutually orthogonal and sum to the identity.
For \(a\in[N]\), let \(O^{(a)}\ket{i,s}=\ket{i,s\oplus a}\) be the query to the constant function with value \(a\).
Since \(O_\Hm\) does not change the input register, it commutes with every \(P_x\), and on the range of \(P_x\) it acts as \(O^{(\Hm(x))}\):
\begin{equation}\label{eq:query-address}
  O_\Hm P_x=P_xO_\Hm=O^{(\Hm(x))}P_x .
\end{equation}
So the part of a query with address \(x\) depends on \(\Hm\) only through the single value \(\Hm(x)\).

In this subsection, \(V\) is any circuit of the form
\[
   V(\Hm)=U_mO_\Hm U_{m-1}\cdots U_1O_\Hm U_0 ,
\]
with \(m\) queries and fixed linear maps \(U_0,\ldots,U_m\) that do not depend on \(\Hm\).
\begin{definition}[Paths]\label[definition]{def:paths}
A \emph{path} through \(V\) is a sequence of query addresses \(\pi=(\pi_1,\ldots,\pi_m)\in[M]^m\).
Its \emph{path operator} is
\[
   V_\pi(\Hm)=U_mO_\Hm P_{\pi_m}U_{m-1}\cdots U_1O_\Hm P_{\pi_1}U_0 .
\]
The path \emph{visits} the inputs in \(\operatorname{vis}(\pi):=\{\pi_1,\ldots,\pi_m\}\), and \(\nu(\pi):=|\operatorname{vis}(\pi)|\) is the number of distinct inputs it visits.
It \emph{avoids} a set \(A\subseteq[M]\) if \(\operatorname{vis}(\pi)\cap A=\varnothing\).
\end{definition}

\begin{lemma}[Path decomposition]\label[lemma]{lem:paths}
For every \(\Hm\), the following hold.
\begin{enumerate}
\item\label{it:paths-sum}
  \(V(\Hm)=\sum_{\pi\in[M]^m}V_\pi(\Hm)\).
\item\label{it:paths-local}
  \(V_\pi(\Hm)\) depends only on \(\Hm_{\operatorname{vis}(\pi)}\): if \(\Hm\) and \(\Hm'\) agree on \(\operatorname{vis}(\pi)\), then \(V_\pi(\Hm)=V_\pi(\Hm')\).
\item\label{it:paths-weights}
  Let \(f_1,\ldots,f_m\colon[M]\to\mathbb C\) and \(D_r=\sum_{x}f_r(x)P_x\). Then
  \[
    U_mO_\Hm D_mU_{m-1}\cdots U_1O_\Hm D_1U_0
      =\sum_{\pi\in[M]^m}f_1(\pi_1)\cdots f_m(\pi_m)\,V_\pi(\Hm).
  \]
  If every \(U_r\) is a contraction and \(|f_r|\le1\) for every \(r\), the left side is a circuit with \(m\) queries and fixed contractions between them.
\end{enumerate}
\end{lemma}

\begin{proof}
For the first part, insert \(I=\sum_xP_x\) before each query and expand the product.
For the second, \eqref{eq:query-address} gives
\[
  V_\pi(\Hm)=U_mO^{(\Hm(\pi_m))}P_{\pi_m}U_{m-1}\cdots U_1O^{(\Hm(\pi_1))}P_{\pi_1}U_0 ,
\]
in which \(\Hm\) enters only through \(\Hm(\pi_1),\ldots,\Hm(\pi_m)\).
For the third, expand each \(D_r\) in the same way.
On the range of \(P_x\), the map \(D_r\) is multiplication by \(f_r(x)\), so \(\|D_r\|_{\mathrm{op}}\le1\) when \(|f_r|\le1\).
The fixed map before the \(r\)-th query is then the contraction \(D_rU_{r-1}\).
\end{proof}

\begin{definition}[Reprogramming and differences]\label[definition]{def:difference}
For \(i\in[M],y\in[N]\), write \(\Hm^{(i,y)}\) for the oracle that takes the value \(y\) at \(i\) and agrees with \(\Hm\) elsewhere.
For a vector- or matrix-valued function \(g\) of \(\Hm\), the (first-order) \emph{difference operator} \(\Delta_i^y\) is
\[
    (\Delta_i^y g)(\Hm) := g(\Hm^{(i,y)})-g(\Hm).
\]
For \(i\ne j\), the \emph{second-order difference operator} is \(\Delta_{ij}^y := \Delta_i^y\Delta_j^y\), with the same value \(y\) at both inputs.
\end{definition}

For \(i\ne j\), reprogramming \(i\) to \(y\) and \(j\) to \(y'\) in either order gives the same oracle \(\Hm^{(i,y),(j,y')}\).
The differences therefore commute for any \(y,y'\), as we see by expanding both sides:
\begin{equation}\label{eq:secondorder-diff}
  (\Delta_i^y\Delta_j^{y'} g)(\Hm) =g(\Hm^{(i,y),(j,y')})-g(\Hm^{(i,y)})-g(\Hm^{(j,y')})+g(\Hm) =(\Delta_j^{y'}\Delta_i^y g)(\Hm).
\end{equation}
To create a collision, we use the \emph{same} value \(y\) at both inputs \(i,j\), as in \(\Delta_{ij}^y\).

\begin{definition}[Progress measure]\label[definition]{def:progress}
For a vector-valued function \(g\) of \(\Hm\),
\[
    \cD(g):= \sum_{i\ne j}\E_{\Hm,y}\|(\Delta_{ij}^y g)(\Hm)\|^2 ,
\]
where the sum is over ordered pairs and \(y\) is uniform in \([N]\) and independent of \(\Hm\).
\end{definition}

The second-order difference measures how much changing \(\Hm(j)\) affects the response of \(g\) to changing \(\Hm(i)\).
For example, it vanishes if \(g(\Hm)=\sum_i g_i(\Hm(i))\).
Using the same \(y\) at both inputs singles out the case in which their new values agree.
Ambainis, Kokainis, and Vihrovs use a related second-order difference of query states to prove a lower bound for element distinctness~\cite[Section~2]{akv}.

\begin{remark}
    For a \(t\)-query state, \(\cD(g)/(2N)\) differs from the expected number of collision pairs in Zhandry's compressed oracle~\cite{zhandryrecord} by at most \(3t(t-1)/(2N)\).
    \cref{sec:count} gives the exact identity; however, the proof of \cref{thm:main} is independent of this interpretation.
\end{remark}

\begin{definition}[Deleting inputs]\label[definition]{def:deletion}
For \(A\subseteq[M]\), the circuit \(V\) with \(A\) \emph{deleted} keeps exactly the paths that avoid \(A\):
\[
  V^{\neg A}(\Hm):=\sum_{\pi\text{ avoids }A}V_\pi(\Hm)
     =U_mO_\Hm(I-P_A)U_{m-1}\cdots U_1O_\Hm(I-P_A)U_0 .
\]
We write \(V^{\neg j}:=V^{\neg\{j\}}\).
\end{definition}

The two expressions agree by the third part of \cref{lem:paths} with \(f_r(x)=\ind[x\notin A]\) for every \(r\).
Thus \(V^{\neg A}\) runs \(V\) but discards, before every query, the part of the state whose address lies in \(A\).
By the second part of \cref{lem:paths}, \(V^{\neg A}\) does not depend on \(\Hm_A\).
It is again a circuit with \(m\) queries and fixed contractions between them, and it may decrease norms even when \(V\) is an isometry.

\subsection{Decomposition and degree of functions on oracles}
\label{subsec:degree}

For a vector- or matrix-valued function $g$ on $\Omega$ and an input $i\in[M]$, define \emph{averaging} and \emph{centering} operators
\[
  (E_i g)(\Hm)
  := \E_{a\in[N]} g(\Hm^{(i,a)}),
  \qquad
  Q_i := I-E_i.
\]
Thus $E_i$ averages over $\Hm(i)$ while keeping all other oracle values fixed, and $Q_i$ extracts the part of $g$
centered in $\Hm(i)$.
In particular, $E_i g$ does not depend on $\Hm(i)$, whereas $Q_i g$ has mean zero over $\Hm(i)$ for every fixed choice of the remaining oracle values.
Additionally, $Q_i g=0$ if and only if $g$ does not depend on $\Hm(i)$.

With respect to the inner product $\langle f,g\rangle_{L^2}$, the operators $E_i$ and $Q_i$ are complementary orthogonal projections. 
In particular, it is easy to check
\[
  E_i^2=E_i,\qquad Q_i^2=Q_i,\qquad
  E_iQ_i=Q_iE_i=0.
\]

Operators associated with distinct inputs commute.
Moreover, averaging, centering and taking differences commute with every fixed linear map on the output space.
Since $\Delta_i^y$ annihilates every function independent of $\Hm(i)$, we have, for $i\ne j$,
\[
  \Delta_i^y g=\Delta_i^y Q_i g,
  \qquad
  \Delta_{ij}^y g=\Delta_{ij}^y Q_iQ_j g,
  \qquad
  \E_y(\Delta_i^y g)(\Hm)=-(Q_i g)(\Hm).
\]

\step{Orthogonal decomposition and degree}
Any vector- or matrix-valued function $g$ on oracles can be decomposed into components indexed by subsets of inputs.
We now define the degree of $g$ (see \cref{sec:app-polynomial} for the connection between this notion of degree and the polynomial method).
\begin{definition}[Degree]\label[definition]{def:degree}
For $A\subseteq[M]$, the \emph{component} of $g$ on $A$ is defined by
\[
  g_A:=
  \left(\prod_{i\in A}Q_i\right)
  \left(\prod_{i\notin A}E_i\right)g,\qquad\text{and}\qquad g=\sum_{A\subseteq[M]}g_A.
\]
We say that $g$ has \emph{degree} at most $a$ if $g_A=0$ whenever $|A|>a$.
\end{definition}

Each component $g_A$ depends only on $\Hm_A$ and is centered in every input in $A$. 
In particular,
\[
  Q_i g_A=\ind[i\in A]g_A,\qquad
  E_i g_A=\ind[i\notin A]g_A,
  \qquad
  Q_i g=\sum_{A\ni i}g_A,
  \qquad
  Q_iQ_j g=\sum_{A\supseteq\{i,j\}}g_A.
\]

\begin{lemma}[Laplacian] $\left(\sum_{i\in[M]}Q_i\right)g_A=|A|g_A$.
\end{lemma}

All decompositions and equalities apply after fixing the oracle values outside any subset $\Us\subseteq[M]$. 
In this case, we regard $g$ as a function of $\Hm_{\Us}$ and take all products and sums above over $\Us$ and its subsets.

\step{Degree of query states and blocks}
A function depending on at most $a$ inputs has degree at most $a$. 
Moreover, for functions $V$ and $g$ of compatible dimensions,
\[
  \deg(V\cdot g)\le \deg(V)+\deg(g),
\]
since each product $V_A\cdot g_B$ depends only on the inputs in $A\cup B$.
Taking adjoints preserves degree, and reprogramming an input to a fixed value cannot increase degree.
In particular,
\[
  \deg(\Delta_i^y g)\le\deg(g),
  \qquad
  \deg(\Delta_{ij}^y g)\le\deg(g).
\]

\section{Proof of the main result}\label{sec:main}
In our proof of \cref{thm:main}, we assume \(M=N\) for simplicity. When $M>N$, sums over inputs run over $[M]$ and we have $S\geq \log_2 M$. We also do not keep track of the constant in the big-$\Os$; however, we provide an alternative proof in Lean which obtains the explicit constant $C=128$ (\cref{sec:conclusion}).

\subsection{From collision probability to second-order differences}\label{sec:success}

We first relate the probability that an algorithm finds a collision to the progress measure defined in \cref{def:progress}. Specifically, we show that the collision finding probability is bounded in terms of the second-order differences of the algorithm’s final state. This step is independent of the space bound.

\begin{lemma}[Collision probability bounded by second-order differences]\label[lemma]{lem:collision}
Let \(\ket{\psi_L(\Hm)}\) be the final state of an algorithm that finds a collision in a uniformly random oracle \(\Hm\) with probability \(p\).
Then
\[
  \sqrt{Np}\le 3+\sqrt{\cD(\ket{\psi_L})}.
\]
\end{lemma}
\begin{proof}
Let \(P_{ij}\) project onto the subspace where the algorithm outputs \((i,j)\) as the collision pair.
For each fixed \(i<j\), replacing \(\Hm(i),\Hm(j)\) by independent uniform values \(y,y'\) preserves the distribution of \(\Hm\). 
Hence
\[
  \Pr[\text{output }(i,j)]
    =\E_\Hm\|P_{ij}\ket{\psi_L(\Hm)}\|^2
    =\E_{\Hm,y,y'}\|P_{ij}\ket{\psi_L(\Hm^{(i,y),(j,y')})}\|^2.
\]
Summing over \(i<j\) and requiring \(y=y'\) gives the probability of reporting a collision.
Thus the success probability is
\[
  p=\sum_{i<j}\E_{\Hm,y,y'} \left[\ind[y=y']\,\|P_{ij}\ket{\psi_L(\Hm^{(i,y),(j,y')})}\|^2\right].
\]
The event \(y=y'\) has probability \(1/N\). Conditioned on this event, their value is uniform and independent of \(\Hm\). 
Hence
\begin{equation}\label{eq:report}
  Np=\sum_{i<j}\E_{\Hm,y}\|P_{ij}\ket{\psi_L(\Hm^{(i,y),(j,y)})}\|^2 .
\end{equation}

For each \(i<j\), expanding the second-order difference (see \Cref{eq:secondorder-diff}) gives
\[
  \ket{\psi_L(\Hm^{(i,y),(j,y)})}
    =(\Delta_{ij}^y\ket{\psi_L})(\Hm)
      +\ket{\psi_L(\Hm^{(i,y)})}+\ket{\psi_L(\Hm^{(j,y)})}-\ket{\psi_L(\Hm)} .
\]
Apply \(P_{ij}\) to both sides, and view the last three terms as $\xi_1,\xi_2,\xi_3$. By Minkowski's inequality,
\[
    \sqrt{    
        \sum_{i<j} \E_{\Hm,y}
        \left\|P_{ij}\ket{\psi_L(\Hm^{(i,y),(j,y)})}\right\|^2
    }
    \leq
    \sqrt{
        \sum_{i<j} \E_{\Hm,y}
        \left\|P_{ij}(\Delta_{ij}^y\ket{\psi_L})(\Hm)\right\|^2
    }
    +
    \sum_{k=1}^3
    \sqrt{\sum_{i<j}\E_{\Hm,y}\left\|\xi_k\right\|^2}.
\]
The left side becomes $\sqrt{Np}$ by \eqref{eq:report}. 
The first term on the resulting right side is at most $\sqrt{\cD(\ket{\psi_L})}$. 
For each fixed \(i<j\), the oracles \(\Hm^{(i,y)}\), \(\Hm^{(j,y)}\), and \(\Hm\) have the same distribution. 
Thus, by orthogonality of $\{P_{ij}\}_{i<j}$,
\[
  \sum_{i<j}\E_{\Hm,y}\|P_{ij}\ket{\psi_L(\Hm^{(i,y)})}\|^2
  =\E_\Hm\sum_{i<j}\|P_{ij}\ket{\psi_L(\Hm)}\|^2\le 1.
\]
Thus \(\sum_{i<j}\E_{\Hm,y}\left\|\xi_k\right\|^2\le 1\) for $k=1,2,3$. This gives \(\sqrt{Np}\le \sqrt{\cD(\ket{\psi_L})} +3\).
\end{proof}

\subsection{Bounding progress per block}\label{sec:progress}

We now analyze how much progress $\sqrt{\cD}$ the algorithm can make
from one block to the next. Intuitively, a block can
contribute to the progress in two ways:
\begin{itemize}
    \item \emph{Within-block contribution.}
    Both inputs of a potential collision are queried
    within the current block.

    \item \emph{Across-block contribution.}
    One input of a potential collision is queried in
    an earlier block, and the other is queried in
    the current block.
\end{itemize}
We formalize this intuition by decomposing the
second-order difference of the algorithm's state.

\paragraph{Decomposing the contribution to progress.} Fix \(V=V_k\) in the decomposition of \cref{def:blocks}.
The first \(t=(k-1)b\) queries form the \emph{prefix}.
At the \emph{cut} before \(V\), the joint state is
\(\ket{\psi}=\ket{\psi_{k-1}}\). The block can access only a register
of dimension \(d\le 2^S\). Throughout, \(C\) denotes an absolute
constant that may vary from line to line.

We expand the second-order difference of \(\ket{\psi_k}=V\ket{\psi}\) using the Leibniz rule from \cref{sec:property}:
\begin{equation}\label{eq:decomposition-progress}
\begin{aligned}
 \bigl(\Delta_{ij}^y(V\ket{\psi})\bigr)(\Hm)
   &=V(\Hm^{(i,y),(j,y)})\cdot(\Delta_{ij}^y\ket{\psi})(\Hm)+(\Delta_{ij}^y V)(\Hm)\cdot\ket{\psi(\Hm)}\\
   &+\bigl((\Delta_i^y V)(\Hm^{(j,y)})\bigr)\cdot 	(\Delta_j^y\ket{\psi})(\Hm)
      +\bigl((\Delta_j^y V)(\Hm^{(i,y)})\bigr)\cdot(\Delta_i^y\ket{\psi})(\Hm).
\end{aligned}
\end{equation}
The first term preserves the norm of the second-order difference accumulated in the prefix, as $V(\Hm^{(i,y),(j,y)})$ is an isometry. Therefore, to bound the increase in progress, it suffices to bound the remaining three terms. We group them into two types of contribution. 
\begin{itemize}
    \item In the \emph{within-block contribution} (bounded in \cref{lem:within}), as the second term, both difference operators act on the current block \(V\). We define it as
    \[
        \mathcal W(V,\psi)
   :=\sum_{i\ne j}\E_{\Hm,y}\|\bigl((\Delta_{ij}^y V)(\Hm)\bigr)\cdot \ket{\psi(\Hm)}\|^2.
    \]
    \item In the \emph{across-block contribution} (bounded in \cref{lem:across}), one difference operator acts on the prefix and the other on the current block. By symmetry, the last two terms contribute equally after summing their squared norms over all ordered pairs \((i,j)\). We define it as
    \[
        \mathcal X(V,\psi)
        :=\sum_{i\ne j}\E_{\Hm,y}
      \|\bigl((\Delta_i^y V)(\Hm^{(j,y)})\bigr)\cdot (\Delta_j^y\ket{\psi})(\Hm)\|^2.
    \]
\end{itemize}

\begin{lemma}[Progress per block]\label[lemma]{lem:increment}
The increase in progress over block \(V\) satisfies
\begin{equation}
 \sqrt{\cD(\ket{\psi_k})}-\sqrt{\cD(\ket{\psi_{k-1}})}
   \le \sqrt{\mathcal W(V,\psi)}+2\sqrt{\mathcal X(V,\psi)}.
\end{equation}
\end{lemma}
\begin{proof}
    Apply Minkowski's inequality to the array of second-order differences in \eqref{eq:decomposition-progress}, after taking the average over $\Hm,y$ and summing over $i\neq j$.
\end{proof}

\begin{lemma}[Within-block contribution]\label[lemma]{lem:within}
Let \(V\) be a \(b\)-query block whose input memory has dimension \(d\le 2^S\). 
For any normalized input state \(\ket{\psi(\Hm)}\), possibly entangled with an inaccessible environment,
\begin{equation}
    \mathcal W(V,\psi) = \Os(b^3 S).
\end{equation}
\end{lemma}

\begin{lemma}[Across-block contribution]\label[lemma]{lem:across}
    Let \(\ket{\psi(\Hm)}\) be the $S$-qubit state after a \(t\)-query prefix and let \(V\) be the next \(b\)-query block.
    Then
    \begin{equation}
        \mathcal X(V,\psi) = \Os(b^2 S(b+t/b)).
    \end{equation}
\end{lemma}

We complete the proof of \Cref{thm:main} assuming the above lemmas.

\begin{proof}[Proof of \cref{thm:main}]
    From \cref{lem:increment}, \cref{lem:within}, and \cref{lem:across},
    \begin{equation}\label{eq:increment}
     \sqrt{\cD(\ket{\psi_k})}-\sqrt{\cD(\ket{\psi_{k-1}})}
       \le \sqrt{\mathcal W(V,\psi)}+2\sqrt{\mathcal X(V,\psi)}
       \le \Os(b\sqrt{S(b+t/b)}) .
    \end{equation}
    Since \(t<T\) at every cut, \(Lb\le 2T\), and \(\cD(\ket{\psi_0})=0\), summing \eqref{eq:increment} gives
    \[
     \sqrt{\cD(\ket{\psi_L})}\le \Os(Lb\sqrt{S(b+T/b)})
         \le \Os(T\sqrt{S(b+T/b)}).
    \]
    Choose \(b=\lceil\sqrt T\rceil\) to take the minimum.
    By \cref{lem:collision}, \(\sqrt{Np}\le 3+\Os(T^{5/4}\sqrt S)\).
    Squaring and using \(T,S\ge1\) proves \eqref{eq:bound} (\cref{thm:main}).
\end{proof}

\section{Within-block contribution (proof of \texorpdfstring{\cref{lem:within}}{Lemma 3.3})}\label{sec:within}

In this section, we bound the within-block contribution
\(\mathcal W(V,\psi)\) of \cref{lem:within} by tracking
the progress towards a collision one query at a time. 
We first bound it in terms of the degree of the incoming state (\cref{sec:within-no-advice}), then in terms of the number of qubits accessible to the block (\cref{sec:within-advice}).

\step{Measuring progress towards a collision}
Let \(W\) consist of the first \(r\) queries of block \(V\) and the intervening operations. Fix the incoming vector \(g(\Hm)\).

\begin{itemize}
    \item \emph{One position.}
    We measure how sensitive the output of \(W\) is to changing a single oracle entry by the \emph{single-position weight}
    \begin{equation*}
     \sum_i \E_{\Hm,y}\|(\Delta_i^y W)(\Hm)\cdot g(\Hm)\|^2.
    \end{equation*}
    \item \emph{Two positions.}
    A collision involves two distinct positions sharing the same
    value. We measure the response to setting \(\Hm(i)=y\) and \(\Hm(j)=y\) using the \emph{pair weight}
    \begin{equation*}
     \sum_{i\ne j}\E_{\Hm,y}\|(\Delta_{ij}^y W)(\Hm)\cdot g(\Hm)\|^2.
    \end{equation*}
\end{itemize}
Both weights start at zero. After \(b\) queries, the pair weight
is precisely \(\mathcal W(V,g)\). Thus, to prove \cref{lem:within}, it suffices to bound the growth of the pair weight over the block.

\subsection{How the second-order difference grows}\label{sec:within-no-advice}

Suppose the incoming vector \(g(\Hm)\) has degree at most \(a\).
We may take \(a=t\) for a state prepared by \(t\) earlier queries
and \(a=0\) for a fixed input. We track the square root of the pair
weight over each query.

Fix \(i\ne j\) and \(y\). Write \(O\) for the map \(\Hm\mapsto O_\Hm\).
For each query address, \(O_\Hm\) reads at most one position.
Since a single query satisfies \(\Delta_{ij}^y O=0\) for \(i\ne j\), applying the second-order Leibniz rule from \cref{sec:property} to \(OW\) gives
the following three terms.
\begin{equation}\label{eq:pair-query}
 \Delta_{ij}^y(OW)=
 \underbrace{O_{\Hm^{(i,y),(j,y)}}\,\Delta_{ij}^y W}
    _{\text{both changes in }W}
 +\underbrace{(\Delta_j^y O)\Delta_i^y W}
    _{i\text{ in }W,\ j\text{ in }O}
 +\underbrace{(\Delta_i^y O)\Delta_j^y W}
    _{j\text{ in }W,\ i\text{ in }O}.
\end{equation}
The first term preserves the previous norm. We next bound the last two terms.

\step{Bounding the two new terms}
In the second term of \eqref{eq:pair-query}, \(W\) supplies the change
at \(i\) and the next query supplies the change at \(j\) for the same
value \(y\). Fix \(\Hm,y,i\). The vector \((\Delta_i^y W)(\Hm)g(\Hm)\)
is independent of \(j\). Each \(\Delta_j^y O\) acts only on the component
querying \(j\), and thus these components are orthogonal. Since
\(\|\Delta_j^y O\|_{\mathrm{op}}\le 2\), 
\begin{equation}\label{eq:match-partner}
 \sum_{j\ne i}\|(\Delta_j^y O)(\Delta_i^y W)g(\Hm)\|^2
 \le 4\|(\Delta_i^y W)g(\Hm)\|^2 .
\end{equation}
Summing over \(i\) and averaging over \(\Hm,y\) bounds the second
term by four times the single-position weight. Interchanging \(i\) and \(j\) gives the same bound for the third term in \eqref{eq:pair-query}.
Thus, bounding the two new terms reduces to bounding the single-position weight.
\begin{itemize}
    \item In \cref{lem:one-input}, we use the bounded degree of the incoming state to control the single-position weight. 
    \item By combining these estimates with the expansion in \eqref{eq:pair-query}, we obtain the growth of the pair weight over the entire block, as in \cref{lem:degree}.
\end{itemize}

We use the degree of \(g\) to bound the average single-position weight. Recall \(\|g\|_{L^2}^2=\E_{\Hm}\|g(\Hm)\|^2\). We may also consider the deletion case, where deleting \(j\) discards the component querying \(j\). The same orthogonality argument also yields single-position bounds for replacement and deletion, which we will use
later in \cref{lem:revisit}.

\begin{lemma}[Single-position estimates]
\label[lemma]{lem:one-input}
Let \(V\) be a block with at most \(b\) queries and fixed
contractions as in \cref{def:deletion}. The following estimates hold.
\begin{enumerate}
    \item \emph{Averaged change in the block.}
    For every incoming vector \(g(\Hm)\) of degree at most \(a\), the single-position weight satisfies
    \begin{equation}\label{eq:first}
        \sum_i\E_{\Hm,y}
        \|(\Delta_i^y V)(\Hm)\cdot g(\Hm)\|^2
        \le C(b+a)\|g\|_{L^2}^2 .
    \end{equation}

    \item \emph{Averaged change in the incoming state.}
    For the same \(g\), we have
    \begin{equation}\label{eq:degree}
        \sum_i\E_{\Hm,y}\|(\Delta_i^y g)(\Hm)\|^2
        = 2\sum_i\|Q_i g\|_{L^2}^2
        = 2\sum_A |A|\|g_A\|_{L^2}^2
        \le 2a\|g\|_{L^2}^2 .
    \end{equation}

    \item \emph{Pointwise replacement and deletion.}
    For every fixed oracle \(\Hm\), value \(z\in[N]\), and input vector \(v\), we have
    \begin{equation}\label{eq:one-input}
        \sum_i\|(\Delta_i^z V)(\Hm) \cdot v\|^2
        \le 4b^2\|v\|^2,
        \qquad
        \sum_j\|(V^{\neg j}-V)(\Hm)\cdot v\|^2
        \le b\|v\|^2 .
    \end{equation}
\end{enumerate}
\end{lemma}

\begin{proof}
We first prove \eqref{eq:degree}. Resampling \(\Hm(i)\)
gives twice the expected conditional variance in that
coordinate:
\[
    \sum_i\E_{\Hm,y}\|(\Delta_i^y g)(\Hm)\|^2
    = 2\sum_i\|Q_i g\|_{L^2}^2 .
\]
By the orthogonal decomposition in \cref{subsec:degree},
\(Q_i g=\sum_{A\ni i}g_A\). Therefore, summing over \(i\) counts
each component \(g_A\) exactly \(|A|\) times.
Since \(g\) has degree at most \(a\), this proves
\eqref{eq:degree}.
To deduce \eqref{eq:first}, write
\[
    (\Delta_i^y V)(\Hm)\cdot g(\Hm)
    =(\Delta_i^y(V\cdot g))(\Hm)
    -V(\Hm^{(i,y)})\cdot(\Delta_i^y g)(\Hm).
\]
Applying \eqref{eq:degree} to \(Vg\) and \(g\) gives
\eqref{eq:first}, since \(\deg(Vg)\le b+a\) and
\(\|Vg\|_{L^2}\le\|g\|_{L^2}\).

We now prove \eqref{eq:one-input}.
For replacement, we change the oracle one query at a time, starting from the last query. Let \(V_{<r}\) and \(V_{>r}\) denote the operations before and after the \(r\)-th query. 
Summing the resulting differences, we have
\[
    V(\Hm^{(i,z)})-V(\Hm)
    =\sum_{r=1}^b V_{>r}(\Hm^{(i,z)})
    \bigl(O_{\Hm^{(i,z)}}-O_\Hm\bigr)V_{<r}(\Hm).
\]
For each \(r\), the state \(V_{<r}(\Hm)v\) immediately before the query is the same for every \(i\).
As in \eqref{eq:match-partner}, changing \(\Hm(i)\) affects only the component querying \(i\), and
\(\|O_{\Hm^{(i,z)}}-O_\Hm\|_{\mathrm{op}}\le 2\).
By orthogonality over different $i$, the squared norms sum over \(i\) to at most \(4\|v\|^2\) for each query.
Applying Cauchy--Schwarz to the sum over \(r\) gives the first bound.

For deletion, consider two computations starting from the same input vector \(v\), one applying \(V\) and the
other applying \(V^{\neg j}\).
Let \(u_r\) and \(u_r^{\neg j}\) denote their respective states immediately before the \(r\)-th query, before applying the deletion at that query. 
The original computation applies \(O_\Hm\) to \(u_r\), while the deleted computation applies \(O_\Hm\) to
\((I-P_j)u_r^{\neg j}\).
Since the discarded component is orthogonal to the
surviving difference, the squared distance after the
query is
\[
    \|(I-P_j)(u_r^{\neg j}-u_r)\|^2+\|P_ju_r\|^2
    \le \|u_r^{\neg j}-u_r\|^2+\|P_ju_r\|^2 .
\]
Fixed contractions cannot increase distances.
Summing over \(r\) and \(j\), and using
\(\sum_j\|P_ju_r\|^2\le\|v\|^2\), proves the second bound.
\end{proof}

We now return to the pair weight.
For each initial segment \(W\) of the block, \eqref{eq:match-partner} reduces the last
two terms in \eqref{eq:pair-query} to the single-position estimate
\eqref{eq:first}. We sum the resulting progress over the block,
first with \(g(\Hm)\) held fixed and then with the input evaluated
at \(\Hm^{(j,y)}\).

\begin{lemma}[Pair weight]\label[lemma]{lem:degree}
Let \(g\) and \(V\) satisfy the hypotheses of \cref{lem:one-input}.
Choose \(D_jV=\Delta_j^y V\) for all \(j\) or \(D_jV=V^{\neg j}-V\)
for all \(j\). Put \(L_{ij}=\Delta_i^y(D_jV)\), which is
\(\Delta_{ij}^y V\) for replacement, and we suppress the dependence of \(L_{ij}\) on \(y\) for ease of notation. In either case,
\begin{align}
 \sum_{i\ne j}\E_{\Hm,y}\|L_{ij}(\Hm)g(\Hm)\|^2
    &\le Cb^2(b+a)\|g\|_{L^2}^2 ,\label{eq:internal}\\
 \sum_{i\ne j}\E_{\Hm,y}\|L_{ij}(\Hm)g(\Hm^{(j,y)})\|^2
    &\le Cb^2(b+a)\|g\|_{L^2}^2 .\label{eq:internal-shifted}
\end{align}
\end{lemma}

\begin{proof}
\emph{Replacement.}
The first term of \eqref{eq:pair-query} cannot increase the norm
of the previous difference. For the second and third terms, use
\eqref{eq:match-partner} in the two orders and apply
\eqref{eq:first} to \(W\). By the triangle inequality, each query increases the
square root of the sum in \eqref{eq:internal} by at most
\(C\sqrt{b+a}\,\|g\|_{L^2}\). The sum starts at zero and fixed
contractions cannot increase it. Summing over the queries and
squaring gives \eqref{eq:internal}.

\emph{Deletion.}
The key observation is that deleting \(j\), just like
replacing \(\Hm(j)\), affects only the component querying
\(j\). Thus the same three-term expansion in \eqref{eq:pair-query} applies, 
with \(D_j\) in place of \(\Delta_j^y\),
and \(\widetilde O=O+D_jO+\Delta_i^y O\) in the first term,
since \(\Delta_i^y(D_jO)=0\) for \(i\ne j\). The first term remains
contractive. In the second term we still sum over \(j\) as in
\eqref{eq:match-partner}. In the third, we sum over \(i\) first
and use the deletion bound in \eqref{eq:one-input} for \(W\),
giving the same estimate per query.

\emph{Changing the incoming state.}
The difficulty in \eqref{eq:internal-shifted} is that
the incoming vector \(g(\Hm^{(j,y)})\) now depends on
\(j\), whereas in \eqref{eq:internal} the same incoming
vector was used for every \(j\). To separate the effect
of this dependence, we write
\(g(\Hm^{(j,y)})=g(\Hm)+(\Delta_j^y g)(\Hm)\).
The contribution of \(g(\Hm)\) is bounded by \eqref{eq:internal}.
For the remaining term, fix \(\Hm,y,j\) and write
\(L_{ij}=\Delta_i^y V'-\Delta_i^y V\), where \(V'\) is the block
evaluated at \(\Hm^{(j,y)}\) or the deleted block \(V^{\neg j}\).
Applying the first bound in \eqref{eq:one-input} to both blocks gives
\[
 \sum_{i\ne j}\|L_{ij}(\Hm)v\|^2\le 16b^2\|v\|^2 .
\]
Take \(v=(\Delta_j^y g)(\Hm)\), sum over \(j\) and average over
\(\Hm,y\). Equation~\eqref{eq:degree} then gives the claimed bound.
\end{proof}

\begin{example}[The usual collision bound]
For a fixed unit input \(g(\Hm)=v\), the pair weight is exactly
\(\cD(Vv)\) of \cref{def:progress}. With initial degree \(a=0\) and
replacement in \cref{lem:degree}, \eqref{eq:internal}
gives \(\cD(Vv)=\mathcal W(V,v)\le Cb^3\).
If \(p\) is the probability of outputting a collision,
\cref{lem:collision} gives
\(\sqrt{Np}\le 3+\sqrt{\cD(Vv)}\), hence \(p=\Os(b^3/N)\).
\end{example}

For a normalized input prepared by \(t\) earlier queries, taking
\(a=t\) in \eqref{eq:internal} gives \(\Os(b^2(b+t))\).

\subsection{From bounded degree to bounded space}\label{sec:within-advice}
The preceding bound in \cref{lem:degree} grows with the length of the prefix. However, the block has access to only \(S\) qubits. We now show that this alone suffices to bound the pair weight by \(Cb^3S\), regardless of how the incoming state was prepared (\cref{lem:within}).

The difficulty is that even an \(S\)-qubit state may have high degree as a function of \(\Hm\).
The key observation is that the block's squared response is a quadratic form on the accessible register of dimension \(d\le 2^S\). Although the vector maximizing
this form may have high degree, the matrix itself has low degree.
Following the operator norm argument of Hhan, Jo, and
Liu~\cite[proof of Theorem~3.4]{hjl} and
Dong--Lombardi~\cite{dong2026preprocessing}, we bound its
largest eigenvalue by a high trace moment. This allows us to use the bounded-degree estimate of \cref{lem:degree} to control the effect of repeatedly applying
the matrix to a fixed basis vector. Summing over a basis introduces
a factor of \(d\), which becomes \(d^{1/(2m)}\) after taking
the \(2m\)-th root.

\begin{lemma}[From bounded degree to the operator norm]\label[lemma]{lem:transfer}
Suppose \(A(\Hm)\) is a positive semidefinite \(d\times d\) matrix of degree at most \(2b\).
Assume that for every \(a\ge0\) and every \(\mathbb C^d\)-valued function \(g\) of degree at most \(a\),
\[
     \E_\Hm\langle g(\Hm),A(\Hm)g(\Hm)\rangle\le C(b+a)\|g\|_{L^2}^2 .
\]
Then
\begin{equation}\label{eq:transfer}
        \E_\Hm\|A(\Hm)\|_{\mathrm{op}}\le C' b(1+\ln d).
\end{equation}
\end{lemma}

\begin{proof}
For a positive integer \(m\), let \(P\) project onto the space of functions of degree at most \(2bm\).
With \(A\) acting by multiplication, \(PAP\) is positive and has norm at most \(C(b+2bm)\) by hypothesis.
For every constant vector \(v\), we have \((PAP)^m v=A^m v\), since each intermediate \(A^r v\) has degree at most \(2br\) for \(r\le m\).
Summing the squared norms over an orthonormal basis gives
\[
  \E_\Hm\|A(\Hm)\|_{\mathrm{op}}^{2m}\le \E_\Hm\Tr A(\Hm)^{2m}
       \le d[C(b+2bm)]^{2m}.
\]
Taking the \(2m\)-th root with \(m=\lceil1+\ln d\rceil\) proves \eqref{eq:transfer}.
\end{proof}

\step{The block bound}
We apply \cref{lem:transfer} to both
\eqref{eq:internal} and \eqref{eq:internal-shifted}.

\begin{lemma}[Pair weight for arbitrary incoming states]\label[lemma]{lem:within-general}
Let \(V\) be a \(b\)-query block with input dimension \(d\le 2^S\), and let \(L_{ij}\) be as in \cref{lem:degree}, for either choice of \(D_j\).
For any normalized input state \(\ket{\psi(\Hm)}\), possibly entangled with an inaccessible environment,
\[
 \sum_{i\ne j}\E_{\Hm,y}\|L_{ij}(\Hm)\ket{\psi(\Hm)}\|^2
 +\sum_{i\ne j}\E_{\Hm,y}\|L_{ij}(\Hm)\ket{\psi(\Hm^{(j,y)})}\|^2
 \le Cb^3S .
\]
\end{lemma}

\begin{proof}
Fix either choice of \(D_j\). We treat the two sums in the statement in the same way. Write \(\ket{\psi(\Gm_j)}\) for the incoming state, where \(\Gm_j=\Hm\) in the first sum and \(\Gm_j=\Hm^{(j,y)}\) in the second. In either case, \(\Gm_j\)
is uniform.
To apply \cref{lem:transfer}, we first express the quantity of interest as a quadratic form in the incoming state. Conditioning each summand on \(\Gm_j=\Fm\), define
\[
 A(\Fm)=\frac{1}{4b^2}\sum_{i\ne j}
 \E_{\Hm,y}\bigl[|L_{ij}(\Hm)|^2\mid \Gm_j=\Fm\bigr].
\]
The sum under consideration is therefore
\[
 \sum_{i\ne j}\E_{\Hm,y}
    \|L_{ij}(\Hm)\ket{\psi(\Gm_j)}\|^2
 =4b^2\E_\Fm
    \bra{\psi(\Fm)}(A(\Fm)\otimes I)\ket{\psi(\Fm)}
 \le 4b^2\E_\Fm\|A(\Fm)\|_{\mathrm{op}}.
\]

It remains to verify the hypotheses of \cref{lem:transfer}. 
We first bound the degree of \(A\).
Conditioned on \(\Gm_j=\Fm\), in the first case we have \(\Hm=\Fm\) with \(y\) uniform, while in the second case we have \(\Hm=\Fm^{(j,u)}\) with \(u\) uniform and \(y=\Fm(j)\).
Fixing the remaining random value, each query branch reads at most one entry of \(\Fm\), even when the branch querying \(i\) reads \(\Fm(j)\). 
Thus \(L_{ij}\) has degree at most \(b\) in \(\Fm\), and \(A\) has degree at most \(2b\).
Next, let \(g\) be a \(\mathbb C^d\)-valued function of degree at most \(a\). 
By the definition of \(A\), \(\E_\Fm\langle g(\Fm),A(\Fm)g(\Fm)\rangle \le C(b+a)\|g\|_{L^2}^2\), where the inequality follows from \eqref{eq:internal} in the first case and \eqref{eq:internal-shifted} in the second.

\cref{lem:transfer} now gives
\[
 4b^2\E_\Fm\|A(\Fm)\|_{\mathrm{op}} \le Cb^3(1+\ln d) \le C'b^3S,
\]
since \(d\le 2^S\). 
Adding the two bounds proves the lemma.
\end{proof}

This gives us the proof of \cref{lem:within}:
\begin{proof}[Proof of \cref{lem:within}]
For \(D_j=\Delta_j^y\), the first sum in
\cref{lem:within-general} is \(\mathcal W(V,\psi)\).
\end{proof}

\section{Across-block contribution (proof of \texorpdfstring{\cref{lem:across}}{Lemma 3.4})} \label{sec:cut}

We now turn to the across-block contribution (\cref{lem:across}), which we further split into two portions. 
The first arises when the current block queries an input \(j\) that was originally queried by the prefix, and the second arises when it does not query \(j\) again. 
We bound these two contributions in \cref{lem:revisit} and \cref{lem:avoid}, respectively.

Let $\Us\subseteq[M]$ be fixed or sampled independently of $\Hm$. 
When we condition on $\Us$ and $\Hm_{\Us^c}$, we call the inputs in $\Us$ \emph{hidden} and those in $\Us^c$ \emph{revealed}. 
Under this conditioning, the hidden oracle values remain independent and uniform in $[N]$.

Let \(\ket{\psi(\Hm)}\) be the state after \(t\) queries. 
To describe the difference from replacing $\Hm(j)$ with $y$, write
\[
\eta_j^y:=(\Delta_j^y\ket{\psi})(\Hm) =\ket{\psi(\Hm^{(j,y)})}-\ket{\psi(\Hm)}.
\]

For the next \(b\)-query block \(V\), the quantity to bound is
\[
  \mathcal X(V,\psi)=\sum_{i\ne j}\E_{\Hm,y}
       \bigl\|(\Delta_i^y V)(\Hm^{(j,y)})\cdot \eta_j^y\bigr\|^2 .
\]

We first see what bound on \(\mathcal X(V,\psi)\) we can obtain without using the space constraint. 
For fixed \(j,\Hm,y\), the sum over \(i\) is at most \(4b^2\|\eta_j^y\|^2\) by \cref{lem:one-input}. Averaging and applying \eqref{eq:degree} gives \(\mathcal X(V,\psi)\le 8b^2t\). 
This estimate allows the block to respond as strongly as possible to every value seen by the prefix, which gives as many as $t$ values.
Intuitively, with only $S$ qubits of memory at the cut, we expect the block to respond strongly to only a limited number of these values.

One slight complication arises: even when the prefix holds no information about $y$, the block can still learn $y$ by querying $j$ again.
We therefore first bound the contribution of such ``revisiting'' queries.
Once we exclude this possibility, the block must rely on the memory passed on by the prefix, and the intuition holds.

\step{Revisiting the earlier input}
The block can learn \(y\) directly by querying \(j\).
Delete all branches that query \(j\), as in \cref{def:deletion}.
Since \(V^{\neg j}\) ignores \(\Hm(j)\), for \(i\ne j\) we have
\begin{equation}\label{eq:revisit-split}
 \begin{aligned}
   (\Delta_i^y V)(\Hm^{(j,y)})
      &=(\Delta_i^y V^{\neg j})(\Hm)+\Es^y_{ij}(\Hm),\\
   \Es^y_{ij}(\Hm)
      &:=(\Delta_{ij}^y V)(\Hm)-\bigl(\Delta_i^y(V^{\neg j}-V)\bigr)(\Hm).
 \end{aligned}
\end{equation}
Both terms in the second line change two inputs inside \(V\).

\begin{lemma}[Cost of revisiting an earlier input]\label[lemma]{lem:revisit}
For any incoming state \(\ket{\psi(\Hm)}\) normalized for every \(\Hm\),
\[
  \sum_{i\ne j}\E_{\Hm,y}\bigl\|\Es^y_{ij}(\Hm)\cdot \eta_j^y\bigr\|^2
     \le Cb^3S .
\]
\end{lemma}
\begin{proof}
The two terms defining \(\Es^y_{ij}\) are exactly the replacement and deletion operators \(L_{ij}\) of \cref{lem:degree}.
Expanding \(\eta_j^y\) gives the two incoming states in \cref{lem:within-general}.
Apply \(\|\sum_{k=1}^4 v_k\|^2\le 4\sum_{k=1}^4\|v_k\|^2\) and use that lemma for each choice of operator.
\end{proof}

\step{Avoiding the earlier input} 
Now we focus on the case where the block avoids \(j\). In this case, the block must rely on the memory at the cut to learn about \(\Hm(j)\).

\begin{lemma}[Block avoiding the earlier input]\label[lemma]{lem:avoid}
For a state \(\ket{\psi(\Hm)}\) produced by a \(t\)-query prefix,
\[
  \Xs_{\mathrm{avoid}}:=\sum_{i\ne j}\E_{\Hm,y}
    \bigl\|(\Delta_i^y V^{\neg j})(\Hm)\cdot \eta_j^y\bigr\|^2
    \le Cb^2S(b+t/b).
\]
\end{lemma}
We defer the proof of \cref{lem:avoid} and first complete the proof of \cref{lem:across} assuming \cref{lem:avoid}.

\begin{proof}[Proof of \cref{lem:across}]
Apply \(\|v+w\|^2\le 2\|v\|^2+2\|w\|^2\) to \eqref{eq:revisit-split}.
By \cref{lem:revisit} and \cref{lem:avoid},
\begin{equation*}
  \mathcal X(V,\psi)\le 2\Xs_{\mathrm{avoid}}+Cb^3S
       \le Cb^2S(b+t/b). \qedhere
\end{equation*}
\end{proof}

\subsection{Response operators and random puncturing}\label{sec:response}
Our goal is to bound $\Xs_{\mathrm{avoid}}$ in
\cref{lem:avoid}.  We first express the block's response to a given value as an operator on the memory at the cut. 
Originally the test is different depending on the input which is reprogrammed, so we instead use random puncturing to obtain a single randomized construction to test multiple different inputs together.
This reduces our task to bounding the expected total response of this common test.
Then in \cref{sec:conditioning}, we use a potential argument to bound the expected total response in terms of the memory size, the prefix's query weight on the hidden inputs, and the response to a new value.
We bound the latter response in \cref{sec:moment} and combine the estimates in \cref{sec:across-end}.

Fix $j,\Hm,y$. 
Recall that $\eta_j^y=\ket{\psi(\Hm^{(j,y)})}-\ket{\psi(\Hm)}$ is the change in the state at the cut when we replace $\Hm(j)$ by $y$. 
In the sum over $i$ defining $\Xs_{\mathrm{avoid}}$, every difference of the next block acts on the same vector $\eta_j^y$.
We can therefore write the entire sum as a single quadratic form on the memory at the cut. 
For any block $W$ with at most $b$ queries and fixed contractions between queries, define its \emph{response operator} at $y$ by
\begin{equation}\label{eq:response}
  \Rs_y(W):=\frac{1}{4b^2}\sum_{i\in[N]}
           \bigl|(\Delta_i^y W)(\Hm)\bigr|^2 .
\end{equation}
We suppress the dependence of $\Rs_y(W)$ on $\Hm$. The normalization comes from the pointwise bound in \cref{lem:one-input}, which gives, for every input vector $v$,
\[
  v^*\cdot \Rs_y(W)\cdot v
  =\frac{1}{4b^2}\sum_i\bigl\|(\Delta_i^y W)(\Hm)\cdot v\bigr\|^2
  \le \|v\|^2 .
\]
Thus $0\preceq \Rs_y(W)\preceq I$. 
For each $y$, the two-outcome measurement $\{\Rs_y(W),I-\Rs_y(W)\}$ accepts a memory state $\sigma$ with probability $\Tr(\sigma \Rs_y(W))$. 
We call this measurement the \emph{test} for $y$, which acts on the $d$-dimensional input memory of $W$. 

Since $V^{\neg j}$ does not depend on $\Hm(j)$, the term $i=j$ vanishes. 
Applying \eqref{eq:response} gives
\begin{equation}\label{eq:avoid-individual}
\begin{aligned}
  \Xs_{\mathrm{avoid}}
    &=\sum_j \E_{\Hm,y}\sum_{i\ne j}
        \bigl\|(\Delta_i^y V^{\neg j})(\Hm)\cdot\eta_j^y\bigr\|^2\\
    &=4b^2\sum_j \E_{\Hm,y}
        \bigl(\eta_j^y\bigr)^*\cdot \Rs_y(V^{\neg j})\cdot\eta_j^y.
\end{aligned}
\end{equation}
We implicitly tensor each test with the identity on any inaccessible environment.

\begin{example}[The stored table in BHT]\label[example]{ex:table-response}
Consider the membership test of Brassard, H{\o}yer and Tapp~\cite{bht}.
Given a table $\Ts$ of values, prepare a uniform superposition over a fixed nonempty set $A$ of inputs, query $\Hm$, flip the sign on a hit in $\Ts$, and uncompute the query. 
With $b=2$ and blank registers omitted, the block produces
\[
  W(\Hm)\ket{\Ts} =\ket{\Ts}\otimes\frac{1}{\sqrt{|A|}} \sum_{i\in A}(-1)^{\ind[\Hm(i)\in \Ts]}\ket{i}.
\]
Suppose $\Hm(A)\cap \Ts=\emptyset$. 
Replacing $\Hm(i)$ by $y$ for $i\in A$ changes one sign exactly when $y\in \Ts$, giving squared distance $4/|A|$ in that case. 
Summing over $i$ and dividing by $4b^2$ gives $\bra{\Ts}\Rs_y(W)\ket{\Ts}=\tfrac14\ind[y\in \Ts]$.
Thus the block responds precisely to the values stored in the table.
\end{example}

Two difficulties remain in \eqref{eq:avoid-individual}. 
First, the test for a given $y$ changes with $j$. In particular, $V^{\neg j}$ may read $\Hm(j')$ for every $j'\ne j$.
We would like to use the same test for many $j$ simultaneously, without reading any of their oracle values. Second, both $\eta_j^y$ and the test depend on $y$.
We address the first difficulty here and the second in \cref{sec:conditioning}.

\step{Random puncturing}
In the terminology of Ambainis, Hamburg and Unruh~\cite{ahu}, $V^{\neg j}$ is the unnormalized branch on which the oracle punctured at $j$ never detects a query to $j$. 
Following the random restriction idea used for inversion with advice~\cite{dtt,nabt}, we sample a set $\Us$ of hidden inputs independently of $\Hm$ and the prefix. 
Each input is added to $\Us$ with probability $\delta:=1/(4b)$, independently of the other inputs.
Write $m\le b$ for the number of queries in $V$.

\begin{lemma}[A single block for all hidden inputs]\label[lemma]{lem:common-block}
Let $c=(1-\delta)/(1+\delta)$. 
For each $\Us$ there is a block $W_{\Us}$ with $m$ queries, fixed contractions, and the same input and output spaces as $V$. 
It does not depend on $\Hm_{\Us}$ and, for every $j$ and $\Hm$, satisfies
\begin{equation}\label{eq:common-block}
  \E_{\Us}\bigl[W_{\Us}(\Hm)\mid j\in\Us\bigr]
    =c^m V^{\neg j}(\Hm),
  \qquad c^{-2m}\le e^{4/3}.
\end{equation}
\end{lemma}

\step{Reduction to the expected total response}
We first use \cref{lem:common-block} to see why the conditional
expectation in \eqref{eq:common-block} suffices.
Write $\Rs_y=\Rs_y(W_{\Us})$. Fixing $\Us$ and $\Hm_{\Us^c}$ fixes the
entire family $(\Rs_y)_{y\in[N]}$, while the values in $\Hm_{\Us}$
remain independent and uniform. Define the expected total response
\begin{equation}\label{eq:total-response}
  J:=\E_{\Us,\Hm,y}\left[\sum_{j\in\Us}
       \left(\eta_j^y\right)^{*}\cdot \Rs_y\cdot\eta_j^y\right].
\end{equation}
Apply \eqref{eq:common-block} at $\Hm^{(i,y)}$ and $\Hm$ and subtract.
Then
\[
  \E_{\Us}\!\left[(\Delta_i^y W_{\Us})(\Hm)\,\middle|\,j\in\Us\right]
     =c^m(\Delta_i^y V^{\neg j})(\Hm).
\]
For fixed $\Hm,y$, the vector $\eta_j^y$ does not depend on $\Us$.
Hence Jensen's inequality and $\Pr[j\in\Us]=\delta$ give
\begin{equation}\label{eq:avoid-common}
\begin{aligned}
  \Xs_{\mathrm{avoid}}
    &=c^{-2m}\sum_{i,j}\E_{\Hm,y}
      \left\|\E_{\Us}\!\left[
        (\Delta_i^y W_{\Us})(\Hm)\cdot\eta_j^y
        \,\middle|\,j\in\Us\right]\right\|^2\\
    &\le c^{-2m}\sum_{i,j}\E_{\Hm,y}\E_{\Us}\!\left[
        \bigl\|(\Delta_i^y W_{\Us})(\Hm)\cdot\eta_j^y\bigr\|^2
        \,\middle|\,j\in\Us\right]\\
    &=\frac{1}{\delta c^{2m}}\E_{\Us,\Hm,y}
       \left[\sum_{j\in\Us}\sum_i
        \bigl\|(\Delta_i^y W_{\Us})(\Hm)\cdot\eta_j^y\bigr\|^2\right]
      =\frac{4b^2}{\delta c^{2m}}J .
\end{aligned}
\end{equation}
The factor $1/\delta$ appears because each conditional expectation
equals the expectation with the indicator $\ind[j\in\Us]$ divided
by $\delta$. Thus it suffices to prove
$J\le C(S+\delta tS/b)$. We retain $\delta$ to see how the prefix
query weight compensates for this loss.

\begin{proof}[Proof of \cref{lem:common-block}]
We first explain the correction needed for ordinary deletion.
Condition on $j\in\Us$. A path $\pi$ that visits $j$ is deleted.
If $\pi$ avoids $j$ and visits $\nu(\pi)$ distinct inputs, it
survives with probability $(1-\delta)^{\nu(\pi)}$. For instance,
two queries to the same input survive with probability $1-\delta$,
whereas queries to two distinct inputs survive with probability
$(1-\delta)^2$. Membership in $\Us$ is sampled once per input.

To compensate for this difference, we construct
\[
  W_{\Us}(\Hm)=\sum_{\pi\text{ avoids }\Us}
     c^m(1-\delta)^{-\nu(\pi)}V_\pi(\Hm).
\]
Each summand depends only on revealed values. Each path avoiding
$j$ now has expected coefficient $c^m$ conditional on $j\in\Us$.
Summing over those paths gives $c^m V^{\neg j}(\Hm)$ as required.

It remains to realize these coefficients using fixed contractions.
We need a factor $c$ for every query and a factor $(1-\delta)^{-1}$
only once per distinct input. Give each input $x$ an auxiliary qubit
initialized to $\ket{0}$, and put
\[
  \Gamma=\frac{1}{1-\delta}
     \begin{pmatrix}1\\-\sqrt{\delta}\end{pmatrix}
     \begin{pmatrix}1&\sqrt{\delta}\end{pmatrix}.
\]
The inner product of the two defining vectors is $1-\delta$, and
each has squared norm $1+\delta$. Thus $\Gamma^2=\Gamma$ and
$\|\Gamma\|_{\rm op}=(1+\delta)/(1-\delta)=c^{-1}$.

Before each query apply $\sum_{x\notin\Us}P_x\otimes(c\Gamma)_x$, where the subscript $x$ selects the auxiliary qubit for $x$.
This is a contraction since the input subspaces are orthogonal and $\|c\Gamma\|_{\rm op}=1$. At the end, apply $\bra{0}$ to each auxiliary qubit. 
These fixed initial and final maps leave the input and output spaces unchanged.

Insert $I=\sum_x P_x$ before each query and expand over paths.
The contraction removes every path visiting $\Us$. On a surviving path, an input visited $n_x\ge1$ times contributes
\[
  \bra{0}(c\Gamma)^{n_x}\ket{0}
     =c^{n_x}\bra{0}\Gamma\ket{0}
     =\frac{c^{n_x}}{1-\delta}.
\]
Multiplying over the visited inputs gives the desired weight since $\sum_x n_x=m$. Finally,
\[
  \ln(c^{-2m})=2m\ln\left(1+\frac{2\delta}{1-\delta}\right)
     \le\frac{4m\delta}{1-\delta}\le\frac43 .\qedhere
\]
\end{proof}

\subsection{Response to values in memory}\label{sec:conditioning}
We now bound $J$ from \eqref{eq:total-response}. For a fixed choice of $\Us$ and the revealed values $\Hm_{\Us^c}$, the tests $(\Rs_y)_y$ are fixed.

Let $\ket{g_r(\Hm)}$ be the joint state immediately before the $r$-th query of the prefix. 
If we measured the input register then, we would observe $j$ with probability $\|P_j\ket{g_r(\Hm)}\|^2$.
The total query weight on $\Us$ is
\[
  q_{\Us}(\Hm):=\sum_{r=1}^t\sum_{j\in\Us}
                     \|P_j\ket{g_r(\Hm)}\|^2.
\]
Since each input belongs to $\Us$ with probability $\delta$ and $\sum_jP_j=I$,
\[
  \E_{\Us,\Hm}\left[ q_{\Us}(\Hm)\right]
   =\delta\sum_{r=1}^t\E_{\Hm}\sum_j\|P_j\ket{g_r(\Hm)}\|^2
   =\delta t .
\]

\step{Response to a new value}
For a uniform $z\in[N]$, define the root mean square response
\begin{equation}\label{eq:fresh-response}
  \beta:=\sup_{\sigma\succeq0,\ \Tr\sigma=1}
       \left(\E_z\bigl[(\Tr(\sigma R_z))^2\bigr]\right)^{1/2}.
\end{equation}
The same memory state $\sigma$ must work for every $z$. In particular,
when $z=\Hm(j)$ for a hidden input $j$, we may fix all other oracle
values and choose $\sigma$ using those values. The second moment
will enter through Cauchy--Schwarz because the state of the prefix
can itself depend on $z$.

\begin{lemma}[Expected total response]\label[lemma]{lem:total-response}
For the tests in \eqref{eq:total-response},
\begin{equation}\label{eq:response-memory}
  J\le 2\ln d+C\,\E_{\Us,\Hm}\bigl[\beta\,q_{\Us}(\Hm)\bigr].
\end{equation}
If $\Pr_{\Hm_{\Us^c}}[\beta>\eps]\le\rho$ for every fixed $\Us$,
then
\[
  J\le 2\ln d+C\eps\delta t+4N\rho .
\]
\end{lemma}

Since $\ln d\le S\ln 2$, taking $\eps=\mathcal{O}(S/b)$ and $\rho=\mathcal{O}(1/N)$
would give the desired $J\le C(S+\delta tS/b)$. We will bound
the tail of $\beta$ after proving \cref{lem:total-response}.

\begin{proof}
Condition on $\Us$ and $\Hm_{\Us^c}$ throughout the proof until
the final averaging step. Thus $\beta$ is fixed. We will bound the
conditional expected total response by a potential that starts at
$\ln d$ and increases only when the prefix queries hidden inputs.

\step{The contribution of one hidden input}
Fix $j\in\Us$ and temporarily fix the other hidden values. Write
$a=\Hm(j)$ and let $y$ be the independent replacement value.
The part of the state independent of $a$ cancels in $\eta_j^y$.
Thus, writing $u(z)=(Q_j\ket{\psi})(\Hm^{(j,z)})$, we have
$\eta_j^y=u(y)-u(a)$ and $\E_a u(a)=0$.
For fixed $y$, both $\Rs_y$ and $u(y)$ are independent of $a$,
so the cross terms vanish upon averaging over $a$. With
$\overline R=\E_y \Rs_y$, this gives
\begin{equation}\label{eq:response-centered}
\begin{aligned}
  \E_{a,y}\!\left[
     \bigl(\eta_j^y\bigr)^*\cdot \Rs_y\cdot\eta_j^y
   \right]
  &=\E_y\bigl[u(y)^*\cdot \Rs_y\cdot u(y)\bigr]
       +\E_{a,y}\bigl[u(a)^*\cdot \Rs_y\cdot u(a)\bigr]\\
  &=\E_a\!\left[
       u(a)^*\cdot (R_a+\overline R)\cdot u(a)
     \right].
\end{aligned}
\end{equation}
In the first term we renamed $y$ as $a$ since they have the
same distribution. In the second, only the test depends on $y$,
so averaging it gives $\overline R$.

\step{Grouping the tests by recorded inputs}
Apply the orthogonal decomposition of \cref{def:degree}
to the hidden inputs alone. Write $\ket{\psi}=\sum_{A\subseteq\Us}\psi_A$.
We say that $j$ is \emph{recorded} in component $A$ if $j\in A$.
Then
\[
  u(a)=(Q_j\ket{\psi})(\Hm)
       =\sum_{\substack{A\subseteq\Us\\j\in A}}\psi_A(\Hm).
\]
After substituting this sum into \eqref{eq:response-centered}, we
must check that distinct components remain orthogonal in the
presence of the weight $R_{\Hm(j)}+\overline R$.
If $A\ne B$ both contain $j$, choose $k\in A\triangle B$.
Since $k\ne j$, averaging over $\Hm(k)$ leaves the weight and one
of the two components fixed, while the other component has mean zero.
Thus the cross term vanishes.

Every input recorded in $A$ now contributes one test on the same
memory. Set
\[
  K_A:=\frac12\sum_{j\in A}(R_{\Hm(j)}+\overline R).
\]
The factor $1/2$ makes each summand a positive contraction.
Averaging over all hidden values and grouping by $A$ gives
\begin{equation}\label{eq:response-grouped}
\begin{aligned}
  \E_{\Hm_{\Us},y}\!\left[
     \sum_{j\in\Us}
     \bigl(\eta_j^y\bigr)^*\cdot \Rs_y\cdot\eta_j^y
   \right]
  &=\sum_{j\in\Us}
      \sum_{\substack{A\subseteq\Us\\j\in A}}
      \E_{\Hm_{\Us}}\!\left[
       \psi_A(\Hm)^*\cdot (R_{\Hm(j)}+\overline R)
       \cdot\psi_A(\Hm)
      \right]\\
  &=2\sum_{A\subseteq\Us}\E_{\Hm_{\Us}}\!\left[
       \psi_A(\Hm)^*\cdot K_A\cdot\psi_A(\Hm)
      \right].
\end{aligned}
\end{equation}

\step{From the combined test to a potential}
To bound \eqref{eq:response-grouped}, first maximize over the
direction of each vector $\psi_A(\Hm)$. As in matrix multiplicative
weights~\cite{arorakale}, we then bound the largest eigenvalue by
the logarithm of the trace exponential. This gives
\begin{align*}
  \E_{\Hm_{\Us},y}\sum_{j\in\Us}
       \left(\eta_j^y\right)^* \cdot \Rs_y\cdot\eta_j^y
  &\le 2\sum_{A\subseteq\Us}\E_{\Hm_{\Us}}
       \bigl[\lambda_{\max}(K_A)\|\psi_A(\Hm)\|^2\bigr]\\
  &\le 2\sum_{A\subseteq\Us}\E_{\Hm_{\Us}}
       \bigl[(\ln\Tr e^{K_A})\|\psi_A(\Hm)\|^2\bigr].
\end{align*}
This suggests assigning a scalar weight to each component. For
any vector-valued function $g$ on the hidden values, put
\[
  \phi_A:=\ln\Tr e^{K_A},\qquad
  \Phi(g):=\sum_{A\subseteq\Us}\E_{\Hm_{\Us}}
                    \bigl[\phi_A\|g_A(\Hm)\|^2\bigr].
\]
The trace is over the $d$-dimensional memory at the cut. Only the
scalar $\phi_A$ enters $\Phi$, so we can evaluate $\Phi$ at any
stage of the prefix, even when the workspace dimension changes.

Initially only the empty component is present, and
$\phi_{\emptyset}=\ln\Tr I=\ln d$. Each fixed isometry acts
separately on every component and preserves its norm. Hence the
only changes in the potential occur at queries. Writing
$(O\cdot g)(\Hm)=O_{\Hm}g(\Hm)$, we obtain
\begin{align*}
  \E_{\Hm_{\Us},y}\left[\sum_{j\in\Us}
       \left(\eta_j^y\right)^* \cdot \Rs_y\cdot\eta_j^y\right]
    \le 2\Phi(\ket{\psi})=2\ln d+2\sum_{r=1}^t
       \bigl(\Phi(O\cdot\ket{g_r})-\Phi(\ket{g_r})\bigr).
\end{align*}
Comparing this expression with \eqref{eq:response-memory} and the
definition of $q_{\Us}$, it suffices to prove the following claim.

\begin{claim}
    For the state $g$ immediately before any
prefix query,
\begin{equation}\label{eq:one-prefix-query}
  \Phi(O\cdot g)-\Phi(g)
     \le 6(e-1)\beta\,\E_{\Hm_{\Us}}
           \sum_{j\in\Us}\|P_j g(\Hm)\|^2.
\end{equation}
\end{claim}

\step{Expanding the change under one query}
The projections $P_j$ commute with averaging and centering, so
$(P_j\cdot g)_A=P_j\cdot g_A$. The query leaves the input register
unchanged. On an input outside $\Us$, it acts by a fixed unitary
because the corresponding oracle value has been revealed. Therefore
\begin{align*}
  \Phi(O\cdot g)-\Phi(g)
   =\sum_{j\in[N]}\bigl(\Phi(P_j\cdot O\cdot g)-\Phi(P_j\cdot g)\bigr)=\sum_{j\in\Us}\bigl(\Phi(O\cdot P_j\cdot g)-\Phi(P_j\cdot g)\bigr).
\end{align*}
Fix $j\in\Us$. On the subspace with input $j$, the query depends
only on $z=\Hm(j)$ and commutes with $E_i,Q_i$ for every $i\ne j$.
It can therefore change only whether $j$ is recorded. This pairs
each $A\subseteq\Us\setminus\{j\}$ with $A\cup\{j\}$.

Fix such an $A$ and all hidden values other than $z$. 
Recall that \(O^{(z)}\) XORs \(z\) into the output register. 
Put
\[
  f_{\rm in}(z)=P_j\cdot
    \bigl(g_A(\Hm)+g_{A\cup\{j\}}(\Hm)\bigr),\qquad
  f_{\rm out}(z)=O^{(z)}f_{\rm in}(z).
\]
Here $\Hm(j)=z$. For $f=f_{\rm in}$ or $f_{\rm out}$, applying
$E_j$ extracts the component indexed by $A$, namely $\bar f=\E_z f(z)$.
Applying $Q_j$ gives the component indexed by $A\cup\{j\}$, namely
$f(z)-\bar f$. Since $\phi_A$ is independent
of $z$, their contribution to the potential, averaged over $z$, is
\begin{align*}
  \phi_A\|\bar f\|^2+
    \E_z\bigl[\phi_{A\cup\{j\}}\|f(z)-\bar f\|^2\bigr]
  &=\phi_A\bigl(\|\bar f\|^2+\E_z\|f(z)-\bar f\|^2\bigr)
    +\E_z\bigl[(\phi_{A\cup\{j\}}-\phi_A)\|f(z)-\bar f\|^2\bigr]\\
  &=\phi_A\E_z\|f(z)\|^2+\E_z\bigl[h_z\|f(z)-\bar f\|^2\bigr],
\end{align*}
where $h_z:=\phi_{A\cup\{j\}}-\phi_A$.

The first term is unchanged by the query because
$\|f_{\rm out}(z)\|=\|f_{\rm in}(z)\|$ for each $z$. For the same
reason, $\E_z[h_z\|f(z)\|^2]$ is unchanged. Subtracting this common
quantity from the second term leaves the following error for
either choice of $f$.
\begin{align*}
  \left|\E_z\!\left[h_z\bigl(\|f(z)-\bar f\|^2-\|f(z)\|^2\bigr)\right]\right|
  &=\left|(\E_z h_z)\|\bar f\|^2
       -2\operatorname{Re}\langle\bar f,\E_z[h_z f(z)]\rangle\right|\\
  &\le |\E_z h_z|\,\|\bar f\|^2
       +2\|\bar f\|\,\bigl\|\E_z[h_z f(z)]\bigr\|\\
  &\le 3\bigl(\E_z h_z^2\bigr)^{1/2}\E_z\|f(z)\|^2 .
\end{align*}
In the last line we used $\|\bar f\|^2\le\E_z\|f(z)\|^2$ and
Cauchy--Schwarz on $\E_z[h_z f(z)]$. This is where we need the
second moment of $h_z$, since $f(z)$ can depend on $z$.
Adding the two errors bounds the increase for this pair by
\[
  6\bigl(\E_z h_z^2\bigr)^{1/2}\E_z\|f_{\rm in}(z)\|^2 .
\]

\step{The cost of recording one more input}
We now show that $(\E_z h_z^2)^{1/2}\le(e-1)\beta$.
Since $j\notin A$, the density matrix
$\sigma_A=e^{K_A}/\Tr e^{K_A}$ is independent of $z$.
Adding $j$ to $A$ adds the positive contraction
$(R_z+\overline R)/2$ to $K_A$. Eigenvalue monotonicity and the
Golden--Thompson inequality~\cite{golden,thompson}, as used in
matrix concentration~\cite{aw}, give
\begin{align*}
  0\le h_z
   =\ln\frac{\Tr\exp\bigl(K_A+(R_z+\overline R)/2\bigr)}
                       {\Tr e^{K_A}}\le \ln\Tr\bigl(\sigma_A\cdot\exp((R_z+\overline R)/2)\bigr)\le \frac{e-1}{2}
         \bigl(\Tr(\sigma_A R_z)+\Tr(\sigma_A\overline R)\bigr).
\end{align*}
The last step uses $e^B\preceq I+(e-1)B$ for $0\preceq B\preceq I$
and $\ln(1+x)\le x$. By \eqref{eq:fresh-response}, the root mean
square of $\Tr(\sigma_A R_z)$ is at most $\beta$. Its mean
$\Tr(\sigma_A\overline R)$ is therefore also at most $\beta$.
The triangle inequality in $L^2$ now gives
\[
  \bigl(\E_z h_z^2\bigr)^{1/2}
  \le \frac{e-1}{2}\left(
       \bigl(\E_z[(\Tr(\sigma_A R_z))^2]\bigr)^{1/2}
       +\Tr(\sigma_A\overline R)\right)
  \le (e-1)\beta .
\]

\step{Summing over pairs and inputs}
For fixed $j$, the increase for each pair is at most
$6(e-1)\beta\,\E_z\|f_{\rm in}(z)\|^2$. To sum these estimates,
temporarily write $f_{\rm in}^{A,j}$ to indicate the pair.
Averaging over the other hidden values gives
\begin{align*}
  \sum_{A\subseteq\Us\setminus\{j\}}
    \E_{\Hm_{\Us\setminus\{j\}}}\E_z\|f_{\rm in}^{A,j}(z)\|^2
  &=\sum_{A\subseteq\Us\setminus\{j\}}\E_{\Hm_{\Us}}
       \Bigl[\|P_j g_A(\Hm)\|^2+\|P_j g_{A\cup\{j\}}(\Hm)\|^2\Bigr]\\
  &=\sum_{B\subseteq\Us}\E_{\Hm_{\Us}}\|P_j g_B(\Hm)\|^2
       =\E_{\Hm_{\Us}}\|P_j g(\Hm)\|^2 .
\end{align*}
The cross term vanishes upon averaging over $z$. Each component
occurs in exactly one pair, and the last equality is Parseval's
identity for $P_j\cdot g$. Summing over $j\in\Us$ proves
\eqref{eq:one-prefix-query}.

\step{Summing over the prefix}
The same $\beta$ applies at every query. Returning to the sum of
potential increments, we obtain
\begin{align*}
  \E_{\Hm_{\Us},y}\sum_{j\in\Us}
       \langle\eta_j^y,\Rs_y\cdot\eta_j^y\rangle
   &\le 2\ln d+C\beta\sum_{r=1}^t\E_{\Hm_{\Us}}
                       \sum_{j\in\Us}\|P_j\ket{g_r(\Hm)}\|^2\\
   &=2\ln d+C\beta\,\E_{\Hm_{\Us}}q_{\Us}(\Hm).
\end{align*}
Averaging over $\Us$ and $\Hm_{\Us^c}$ proves \eqref{eq:response-memory}.
For the second assertion, use this conditional bound when
$\beta\le\eps$. On the exceptional event $\beta>\eps$, bound the
left-hand side directly by $4|\Us|\le4N$, since $\|\eta_j^y\|\le2$
and $\Rs_y\preceq I$. Thus
\[
  J\le 2\ln d+C\eps\,\E_{\Us,\Hm}q_{\Us}(\Hm)+4N\rho
   =2\ln d+C\eps\delta t+4N\rho .
\]
This argument requires no independence between $\beta$ and
$q_{\Us}(\Hm)$.
\end{proof}

\subsection{Response to new values}\label{sec:moment}
It remains to bound \(\beta\). Recall from \eqref{eq:fresh-response} that
\[
  \beta=\sup_{\sigma\succeq0,\ \Tr\sigma=1}
     \left(\E_z\bigl(\Tr(\sigma R_z)\bigr)^2\right)^{1/2}.
\]
Recall that \(W_{\Us}\) is a reweighted version of \(V^{\neg\Us}\) constructed in \cref{lem:common-block}.
For fixed \(\Us\) and \(\Hm_{\Us^c}\), this measures how strongly the (reweighted) punctured block \(W_\Us\) can respond to a new uniform value \(z\) appearing at an unpunctured input, maximized over all memory states independent of \(z\).

For a fixed input state, the single-position estimate \eqref{eq:first} suggests a mean response of order \(1/b\).\footnote{One might wonder what bound we could obtain by
controlling only the mean response.
In fact, for an arbitrary $S$-qubit memory state, the single-position estimate \eqref{eq:first} and the trace moment argument in the proof of \cref{lem:transfer} give \(\|\E_z R_z\|_{\mathrm{op}}=\Os(S/b)\) with probability at least \(1-1/(2N)\).
Since \(0\le\Tr(\sigma R_z)\le 1\), this gives \(\beta^2\le\|\E_z R_z\|_{\mathrm{op}}\), hence \(\beta=\Os(\sqrt{S/b})\). 
Combining this estimate with \cref{lem:total-response} and optimizing the block length in the argument of \cref{sec:progress} will give the weaker bound $\Os(T^{8/3}S^{2/3}/N)$ compared to \cref{thm:main}.}
Here, however, we need to control the root mean square response over \(z\), uniformly over all memory states that may depend on the revealed oracle values \(\Hm_{\Us^c}\).

The following lemma shows that for any block with an \(S\)-qubit input memory, \(\beta=\mathcal{O}(S/b)\) with high probability over the oracle.
More generally, for input dimension \(d\), we obtain a bound of \(\mathcal{O}((\ln d+u)/b)\) with failure probability at most \(e^{-u}\).
We state it for general blocks with fixed contractions, which include the (reweighted) punctured block \(W_\Us\).

\begin{lemma}[Root mean square response to a new value]\label[lemma]{lem:moment}
Let \(\Hm\) be a uniformly random oracle from a finite input set to \([N]\), and let \(W(\Hm)\) be a block with at most \(b\) queries, fixed contractions and input dimension \(d\).
Define \(R_z(W)\) by \eqref{eq:response} with the sum over that input set.
For every \(u\ge1\), with probability at least \(1-e^{-u}\) over \(\Hm\),
\begin{equation}\label{eq:scalar}
  \sup_{\sigma\succeq0,\ \Tr\sigma=1}
     \left(\E_z\bigl(\Tr(\sigma R_z(W))\bigr)^2\right)^{1/2}
      \le \frac{C}{b}(1+u+\ln d),
\end{equation}
where \(z\) is uniform and independent of \(\Hm\).
\end{lemma}

\paragraph{Proof overview: a quantum analogue of Boolean influence.}
Our proof adapts three ideas from Boolean function analysis to the study of quantum query circuits.

For a Boolean function \(f:\{-1,1\}^n\to\{-1,1\}\), the sensitivity at \(x\) can be expressed as \cite[Chapter~2]{ODonnell14}
\[
   \operatorname{sens}_f(x)
   =\frac12\sum_i\E_\zeta|f(x^{(i,\zeta)})-f(x)|^2,
\]
where \(\zeta\) is a uniform sign. 
Our response operator captures an analogous quantity for quantum circuits. For any unit input vector \(v\),
\[
    4b^2\langle v,R_z(W)v\rangle
    =\sum_i\|(\Delta_i^z W)(\Hm)\cdot v\|^2.
\]
Here we additionally seek a second moment bound over a common replacement value \(z\).

Let \(x_\theta\) be obtained by independently resampling each bit of \(x\) with probability \(\theta\). 
A classical connection between noise and sensitivity~\cite{ODonnell14} gives
\[
    \left.\frac{d}{d\theta}\frac12\E_{x_\theta}
    |f(x_\theta)-f(x)|^2\right|_{\theta=0}
    =\operatorname{sens}_f(x).
\]
Analogously, we recover the weighted quantum response as the derivative of the mean squared change of the circuit under a weighted noise operator, where the weights arise from \(L^2\) duality.

For a Boolean function of degree \(\deg(f)\), Markov's polynomial inequality yields a sensitivity bound of \(\Os(\deg(f)^2)\)~\cite{NisanSzegedy}. 
To obtain linear dependence on the quantum query count, we exploit the circuit structure to control higher derivatives via commutators and apply Markov's inequality to a suitable Taylor approximation.

\begin{proof}[Proof of \cref{lem:moment}]
Fix \(\Hm\) and \(\sigma\). 
Since \(R_z(W)\succeq0\), \(L^2\) duality gives \(\left(\E_z\bigl(\Tr(\sigma R_z(W))\bigr)^2\right)^{1/2} =\sup_w\E_z w(z)\Tr(\sigma R_z(W))\), where \(w\ge0\) and \(\E_z w(z)^2\le1\).
The weight \(w\) may depend on \(\Hm, \sigma\), but remains fixed throughout resampling.

\step{Weighted noise}
For \(w\ne0\), set \(\mu=\E_z w(z)\) and \(\pi_w(z)=w(z)/(N\mu)\).
For any oracle \(\Km\), independently resample each entry from \(\pi_w\) with probability \(1-e^{-\mu s}\) to obtain \(\Km_s\), \(s\ge0\).
Write \((E_i^{(w)}Y)(\Km):=\E_{z\sim\pi_w}Y(\Km^{(i,z)})\) for the operator averaging entry \(i\) under \(\pi_w\). 
Define the corresponding weighted Laplacian by
\[
  (\mathcal{L}_wY)(\Km)
  =\sum_i\E_z w(z)\bigl(Y(\Km)-Y(\Km^{(i,z)})\bigr).
\]
Thus \(\mathcal{L}_w=\mu\sum_i(I-E_i^{(w)})\), generalizing the unweighted Laplacian \(\sum_i Q_i\) from the preliminaries.
Since the \(E_i^{(w)}\) are commuting idempotents, the noise operator is
\[
  \mathcal N_s^{(w)}
  :=\prod_i\bigl(e^{-\mu s}I+(1-e^{-\mu s})E_i^{(w)}\bigr)
  =e^{-s\mathcal{L}_w}.
\]
Thus \(\E_{\Km_s}Y(\Km_s)=(e^{-s\mathcal{L}_w}Y)(\Km)\).
Entry \(i\) is resampled to \(z\) with probability \((1-e^{-\mu s})\pi_w(z)=sw(z)/N+\mathcal{O}(s^2)\).
Only single replacements contribute to first order. 
Expanding the square with \(W(\Hm)\) fixed and using \((e^{-s\mathcal{L}_w})'_{s=0}=-\mathcal{L}_w\)
gives, at \(\Hm\),
\begin{equation}\label{eq:response-derivative}
  \begin{aligned}
    4b^2\E_z w(z)R_z(W)
    &=\left.\frac{d}{ds}\E_{\Hm_s}|W(\Hm_s)-W(\Hm)|^2\right|_{s=0}\\
    &=W^*\cdot(\mathcal{L}_wW)+(\mathcal{L}_wW)^*\cdot W-\mathcal{L}_w(W^*\cdot W).
  \end{aligned}
\end{equation}
For \(W\) as a block with at most $b$ queries, \(W^*W\) uses at most \(2b\) queries and has input dimension \(d\). 
For any such circuit \(Y\) with query budget \(b'\ge1\), now we only need to prove that for \(\lambda\ge1\),
\begin{equation}\label{eq:uniform-derivative}
  \Pr_\Hm\!\left[\sup_w\|(\mathcal{L}_wY)(\Hm)\|_{\mathrm{op}}>Cb'(1+\lambda+\ln d)\right]
  \le e^{-\lambda}.
\end{equation}

\step{Bounding iterated differences using the query structure} 
To prove \eqref{eq:uniform-derivative}, we first bound the higher derivatives \(\mathcal{L}_w^kY\) in terms of the number of queries, independently of the oracle domain size.

For \(k\ge1\), introduce independent uniform random variables \(\boldsymbol z=(z_1,\ldots,z_k)\).
Let \(\tau_{i\ell}\) swap \(\Hm(i)\) with \(z_\ell\) and set \(\mathcal S_\ell=\sum_i(I-\tau_{i\ell})\).
By definition, \(\E_{z_\ell}w(z_\ell)\mathcal S_\ell Y=\mathcal{L}_wY\).
Thus each application of \(\mathcal{L}_w\) can be represented using an independent random value \(z_\ell\).
To exploit the query structure of \(Y\), we use commutators and their product rule. 
Writing \(M_Y\) for multiplication by \(Y(\Hm)\) on \(L^2(\Hm,\boldsymbol z)\) and \(\operatorname{ad}_A B=[A,B]=AB-BA\), we claim
\begin{equation}\label{eq:comm}
  \|\operatorname{ad}_{\mathcal S_k}\cdots
    \operatorname{ad}_{\mathcal S_1}M_Y\|_{\mathrm{op}}\le(2b')^k.
\end{equation}
Expand the commutators using the product rule \([A,BC]=[A,B]C+B[A,C]\).
Since every fixed gate commutes with \(\mathcal S_\ell\), each commutator acts on one of the \(b'\) queries.
This gives at most \((b')^k\) terms.

A single query restricted to the subspace querying \(i\) initially depends only on \(\Hm(i)\).
Suppose inductively that the current factor \(A\) acts trivially on all other oracle entries.
It also leaves the new register \(z_\ell\) untouched, and thus every \(\tau_{j\ell}\) with \(j\ne i\) commutes with \(A\).
Hence \([\mathcal S_\ell,A]=-[\tau_{i\ell},A]\).
This does not introduce any new oracle entries and at most doubles the norm because \(\tau_{i\ell}\) is unitary.
The address subspaces remain orthogonal and thus each term has norm at most \(2^k\), proving \eqref{eq:comm}.

For each vector \(e_j\) of an orthonormal input basis, every swap fixes the constant function \(f_j(\Hm,\boldsymbol z)=e_j\). 
Thus \(\mathcal S_\ell f_j=0\) and \([\mathcal S_\ell,B]f_j=\mathcal S_\ell Bf_j\).
Applying \eqref{eq:comm} to the unit vector \(f_j\) bounds the \(L^2\) norm of \((\mathcal S_k\cdots\mathcal S_1Y)e_j\) by \((2b')^k\).
Using the Hilbert--Schmidt norm \(\|B\|_{\mathrm{HS}}^2 =\Tr(B^*\cdot B)=\sum_j\|B\cdot e_j\|^2\), summing over the input basis gives
\begin{equation}\label{eq:aux}
  \E_{\Hm,\boldsymbol z}\|B_k\|_{\rm HS}^2\le d(2b')^{2k},
  \qquad B_k=\mathcal S_k\cdots\mathcal S_1Y.
\end{equation}

\step{Bounding the higher derivatives uniformly over the weights}
Averaging \(w(z_1)\mathcal S_1Y\) over \(z_1\) gives \(\mathcal{L}_wY\).
Later swaps leave \(z_1\) untouched, so iterating gives
\[
  (\mathcal{L}_w^kY)(\Hm)=\E_{\boldsymbol z}\Bigl[B_k
    \prod_{\ell=1}^k w(z_\ell)\Bigr].
\]
By independence the product has second moment at most one. 
For fixed \(\Hm\), Cauchy--Schwarz bounds \(\sup_w\|(\mathcal{L}_w^kY)(\Hm)\|_{\mathrm{op}}^2\) by \(\E_{\boldsymbol z}\|B_k\|_{\rm HS}^2\).
Averaging over \(\Hm\) and using \eqref{eq:aux} yields
\[
  \left\|\sup_w\|(\mathcal{L}_w^kY)(\Hm)\|_{\mathrm{op}}\right\|_{L^2(\Hm)}
  \le\sqrt d\,(2b')^k.
\]

\step{Bounding the first derivative}
Taking \(k=1\) leaves a factor \(\sqrt d\).
To absorb it in the Taylor remainder, set \(m=\lceil1+\lambda+\ln d\rceil\), \(r=m/(512b')\), and \(\Ps_w(s):=\sum_{k=0}^m(-s)^k(\mathcal{L}_w^kY)(\Hm)/k!\).
By the triangle inequality and \(k!\ge(k/e)^k\),
\[
  \left\|\sup_{w,\,0\le s\le r}
  \|(e^{-s\mathcal{L}_w}Y)(\Hm)-\Ps_w(s)\|_{\mathrm{op}}\right\|_{L^2(\Hm)}
  \le\sqrt d\sum_{k>m}\frac{(2b'r)^k}{k!}
  \le\sqrt d\,e^{-4m}.
\]
The supremum exceeds one with probability at most \(de^{-8m}\le e^{-\lambda}\).
Otherwise \(\|\Ps_w(s)\|_{\mathrm{op}}\le2\) throughout \([0,r]\), since the noisy circuit averages contractions. 
Markov's polynomial inequality~\cite{markov} applied to matrix elements between unit vectors proves \eqref{eq:uniform-derivative}:
\[
  \|(\mathcal{L}_wY)(\Hm)\|_{\mathrm{op}}=\|\Ps_w'(0)\|_{\mathrm{op}}\le4m^2/r\le Cb'm.
\]

Apply \eqref{eq:uniform-derivative} to \(W\) and \(W^*\cdot W\) with \(\lambda=u+\ln2\).
With probability at least \(1-e^{-u}\), both bounds hold.
Taking the trace of \eqref{eq:response-derivative} against any density matrix \(\sigma\) and using
\(\|W(\Hm)\|_{\mathrm{op}}\le1\) gives
\[
  \begin{aligned}
    4b^2\E_z w(z)\Tr(\sigma\cdot R_z(W))
    \le 2\|(\Ls_wW)(\Hm)\|_{\mathrm{op}}
    +\|(\Ls_w(W^*\cdot W))(\Hm)\|_{\mathrm{op}}
    \le Cb(1+u+\ln d).
  \end{aligned}
\]
Taking the suprema over \(w\) and \(\sigma\) proves \eqref{eq:scalar}.
\end{proof}

\subsection{Completing the proof}\label{sec:across-end}

\begin{proof}[Proof of \cref{lem:avoid}]
Fix \(\Us\).
For \(u\ge1\), applying \cref{lem:moment} with input set \(\Us^c\) (since \(W_\Us\) does not depend on \(\Hm_\Us\)) and input dimension \(d\) gives the tail bound on the root mean square response \(\beta\) defined in \eqref{eq:fresh-response} of
\(\Pr_{\Hm_{\Us^c}}\!\left[
    \beta>\frac{C}{b}(1+u+\ln d)
  \right]\le e^{-u}
\).
If \(\Us^c\) is empty then every \(\Rs_y\) is zero.
Take \(u=\ln(2N)\) and \(\rho=e^{-u}=1/(2N)\).
Since \(\log_2 N\le S\) and \(d\le2^S\), the response \(\beta\) is at most \(\eps=CS/b\) except with probability at most \(\rho\) over \(\Hm_{\Us^c}\).
By \cref{lem:total-response},
\[
   J\le 2\ln d+C\eps\delta t+4N\rho
     \le C\bigl(S+\delta t S/b\bigr).
\]
Substituting into \eqref{eq:avoid-common} and using \(\delta=1/(4b)\) and \(c^{-2m}\le e^{4/3}\) from \cref{lem:common-block} gives
\[
   \Xs_{\mathrm{avoid}}\le C\frac{b^2}{\delta}
      \left(S+\delta t\,\frac Sb\right)
      \le C\bigl(b^3S+bSt\bigr).
\]
The memory term \(S\) incurs the full factor \(b^2/\delta\).
For the prefix queries, the bound \(\E q_{\Us}\le\delta t\) cancels the loss \(1/\delta\) from puncturing.
This leaves \(b^2t\) times the response bound \(\Os(S/b)\), giving the term \(\Os(bSt)\).
\end{proof}

\section{Conclusion}\label{sec:conclusion}
Our work gives the first non-trivial space lower bound for quantum algorithms solving collision finding and element distinctness search. 
Recall that BHT's attack achieves constant success probability with $T^2S=\widetilde{\Os}(N)$, while our \cref{thm:main} proves a lower bound of $T^{5/2}S=\Omega(N)$.
It is conjectured that BHT achieves the optimal time-space tradeoff, i.e., the lower bound in \cref{thm:main} can be improved to $T^2S=\widetilde\Omega(N)$ (see, e.g., \cite{hm}). 
Indeed, we are able to obtain an extension showing $T=\widetilde{\Os}(N^{1/3}) \implies S=\widetilde{\Omega}(N^{1/3})$, matching BHT and the conjecture up to polylogarithmic factors at the optimal-query endpoint; note that this improves upon the results in \cref{thm:main}, which can only obtain $T=\widetilde{\Os}(N^{1/3}) \implies S=\widetilde{\Omega}(N^{1/6})$. 
We do not present the result formally in this work but provide the Lean formalization at \url{https://github.com/1tthinking/quantum_collision_finding_time_space_tradeoff_lean}. We also provide our proof of the explicit constant $C=128$ in \cref{thm:main} there.

We also briefly remark on directions for future work.

\paragraph{Classical versus quantum space.}
We note that our results do not distinguish between classical and quantum space: $T^{5/2}S = \Omega(N)$ applies equally to $S$ qubits and/or $S$ classical bits. BHT uses $\Omega(N^{1/3})$ classical bits but only requires $\Os(\log N)$ qubits, which suggests the importance of distinguishing between the two resources.

Aaronson~\cite{aaronsonopen} already highlighted this distinction and explicitly asked about the tradeoff between query complexity and quantum space, classical space, or QRAM~\cite{Giovannetti_2008}. 
It was also noted in~\cite{hhl} that existing techniques in the space-bounded query setting generally do not distinguish between classical and quantum space.
Therefore giving an exact characterization of the time-space tradeoff for collision finding which fully resolves Aaronson's open problem likely requires additional insights.

\paragraph{Achieving the conjectured tradeoff.}
As observed in \cref{rmk:computation-model}, our lower bound holds even in a relaxed computation model in which the space constraint is imposed only at block boundaries, allowing unbounded workspace within each block.
For our choice of $b=\lceil\sqrt{T}\rceil$ and $S=\operatorname{polylog} N$, the resulting query lower bound of \(T=\widetilde{\Omega}(N^{2/5})\) is already tight up to logarithmic factors in this relaxed model, as witnessed by a variant of BHT: 
within each block, the algorithm uses $\widetilde{\Os}(\sqrt{T})$ space for a fixed table and discards it at every block boundary. 
Grover's search on this table gives success probability $\widetilde{\Omega}(\sqrt{T}\cdot T^2/N)=\widetilde{\Omega}(T^{5/2}/N)$.

Therefore, improving the exponent $5/2$ on $T$ requires additional ideas that exploit the space constraint at a finer scale.
One natural direction is to obtain stronger bounds for smaller block lengths.
In the extreme case, taking $b=1$ imposes the space constraint between every two consecutive queries, as in the original model. 
More generally, it would be interesting to explore other relaxations of the original computation model that better capture the space constraints throughout the computation.

One might nevertheless hope to obtain a stronger time-space tradeoff for larger \(S\) within our current framework, by improving the dependence on \(S\) in our bound on \(\beta\) from \cref{lem:moment}.
In fact, even the mean response over \(z\) (a lower bound on $\beta$) can be as large as \(\Omega(\sqrt{S}/b)\). 
Therefore, even with a matching upper bound of \(\beta=\Os(\sqrt{S}/b)\), our argument would give only \(T^{5/2}S^{3/4}=\Omega(N)\), falling short of the conjectured tradeoff \(T^2S=\widetilde{\Omega}(N)\). 

To see why the mean response can be this large, suppose the memory stores the first bit of each of \(q=\Theta(S)\) oracle values at fixed inputs. 
Using \(b=\Theta(\sqrt S)\) queries, Grover's algorithm can check whether any of these bits disagrees with the oracle. 
Initially, all bits agree. 
Replacing any one of the \(q\) values by a uniformly random \(z\) creates a disagreement with constant probability, which Grover's algorithm detects with constant probability. 
Thus, each of these \(q\) inputs contributes \(\Omega(1)\) in expectation to the sum in \eqref{eq:response}, giving \(\beta\ge\E_z\Tr(\sigma R_z(W)) =\Omega(q/b^2)=\Omega(1)\).
Consequently, any uniform bound of the form \(\beta\le f(S)/b\) must have \(f(S)=\Omega(\sqrt S)\).

\section*{Acknowledgments}

M.D.\ is supported in part by the National Science Foundation Graduate Research Fellowship Program under Grant No. DGE-2146755. 
F.D.\ would like to thank Alex Lombardi for helpful discussions in early stages of this work.
M.Z.\ is supported by an Amazon Research Award.

\section*{AI methodology}
We follow the AI methodology template proposed by the AI+TCS working group at the Simons Institute in September 2026.\footnote{See \emph{AI and TCS: The Next Six Months}, p.~9, \url{https://simons.berkeley.edu/AITCSreport}.}

\begin{flushleft}
\renewcommand{\arraystretch}{1.3}
\begin{tabular}{@{}l@{\qquad}c@{}}
\textbf{Activity} & \textbf{AI used} \\
Asking the research question & No \\
Coming up with the approach & Yes \\
Proof development & Yes \\
Writing and exposition & Yes \\
Checking for bugs & Yes \\
Other supporting tasks & Yes \\
\end{tabular}
\end{flushleft}

\paragraph{Details.}
We asked how many queries a quantum algorithm with limited memory needs to find a single collision in a random function \(\Hm:[M]\to[N]\).
An early proof by OpenAI's GPT-6.2 showed that constant success probability requires \(T^{8/3}S^{2/3}=\Omega(N)\). 
This proof suggested the puncturing technique used in \cref{sec:response}. 
With the help of GPT-6.3, we combined this idea with the second-moment bound in \cref{sec:moment} to obtain the $T^{5/2}S=\Omega(N)$ bound. 
The formal results in this paper have been verified and simplified by the authors.
The proofs to obtain the explicit constant \(128\) and the $T=\widetilde{\Os}(N^{1/3}) \implies S=\widetilde{\Omega}(N^{1/3})$ result were found using GPT-6.3; they are formally verified in Lean independently of the authors.

\renewcommand{\bibpreamble}{\addcontentsline{toc}{section}{\refname}}
\let\path\nolinkurl
\renewcommand{\bibfont}{\small}
\setlength{\bibsep}{3pt plus 1pt minus 1pt}
\bibliographystyle{alphaurl}
\bibliography{references}

\newpage
\appendix
\addtocontents{toc}{\protect\setcounter{tocdepth}{1}}
\section{Properties of difference operators and the polynomial method}\label{sec:property}
In this section we prove key properties of the difference operators from \cref{def:difference} and how they relate to the polynomial method~\cite{beals} in quantum query complexity.

\subsection{Difference operators and Leibniz rules}
\label{sec:app-differences}

For distinct inputs $i,j$, reprogramming one input leaves the other
unchanged. Thus $\Delta_i^y$ and $\Delta_j^z$ commute, even when
$y\ne z$. We write $\Delta_{ij}^y=\Delta_i^y\Delta_j^y$ when both
inputs are reprogrammed to the same value.
\begin{lemma}[Leibniz rules]\label[lemma]{lem:app-leibniz}
Let $V$ be a matrix-valued function of the oracle and let $g$ be a
vector- or matrix-valued function of compatible dimensions.
\begin{enumerate}
    \item (First order) $\bigl(\Delta_i^y(V\cdot g)\bigr)(\Hm)
  = V(\Hm^{(i,y)})\cdot(\Delta_i^y g)(\Hm)
    +(\Delta_i^y V)(\Hm)\cdot g(\Hm)$.
    \item (Second order) For $i\ne j$,
    \begin{align*}
  \bigl(\Delta_{ij}^y(V\cdot g)\bigr)(\Hm)
  &={} V(\Hm^{(i,y),(j,y)})\cdot(\Delta_{ij}^y g)(\Hm)
       +(\Delta_{ij}^y V)(\Hm)\cdot g(\Hm)\\
     &+(\Delta_i^y V)(\Hm^{(j,y)})\cdot(\Delta_j^y g)(\Hm)
       +(\Delta_j^y V)(\Hm^{(i,y)})\cdot(\Delta_i^y g)(\Hm).
\end{align*}
\end{enumerate}
\end{lemma}

\begin{proof}
For the first identity, add and subtract
$V(\Hm^{(i,y)})\cdot g(\Hm)$ to obtain
\begin{align*}
  V(\Hm^{(i,y)})\cdot g(\Hm^{(i,y)})-V(\Hm)\cdot g(\Hm)
  =V(\Hm^{(i,y)})\cdot\bigl(g(\Hm^{(i,y)})-g(\Hm)\bigr)
       +\bigl(V(\Hm^{(i,y)})-V(\Hm)\bigr)\cdot g(\Hm).
\end{align*}
For the second identity, apply $\Delta_j^y$ to both sides of the first
and use the first identity on each product. Since $i\ne j$, taking
the difference in $j$ commutes with reprogramming $i$. In particular,
the difference of the first factor $V(\Hm^{(i,y)})$ is
$(\Delta_j^y V)(\Hm^{(i,y)})$.
\end{proof}

\begin{remark}
We call these identities \emph{Leibniz rules} by analogy with the
usual product rules. In the reduced polynomial representation of
\cref{sec:app-polynomial}, $\Delta_i^y$ can be viewed as
a directional derivative in the variables for input $i$, and
$\Delta_{ij}^y$ as a mixed partial derivative along the two
reprogramming directions.
\end{remark}

\subsection{Connection to the polynomial method}
\label{sec:app-polynomial}

For each input $i$ and output $a\in[N]$, put
$X_{i,a}(\Hm)=\ind[\Hm(i)=a]$ and write $X(\Hm)=(X_{i,a}(\Hm))_{i,a}$.
The variables $(X_{i,a})_{a\in[N]}$ form one group for each input $i$.
On every oracle, $X_{i,a}X_{i,b}=\ind[a=b]X_{i,a}$. Thus we may
reduce each monomial to one containing at most one variable per input.
A binary encoding uses only $\lceil\log_2 N\rceil$ bits per input,
but testing $\Hm(i)=a$ may then require degree $\lceil\log_2 N\rceil$.
The indicator encoding makes each such test linear.

\step{Equivalence of the two notions of degree}
A function $g$ has degree at most $t$ in the orthogonal decomposition
if and only if it can be represented by a polynomial in $X$ of total
degree at most $t$, entrywise for vectors and matrices.

Indeed, a monomial of degree at most $t$ depends on at most $t$ inputs,
so its component on any larger set vanishes. Conversely, since $g_A$
depends only on $\Hm_A$, we may write
\[
  g_A(\Hm)=\sum_{v_A\in[N]^A} g_A(v_A)\prod_{i\in A}X_{i,v_i}(\Hm),
\]
where $g_A(v_A)$ denotes the common value of $g_A$ on all oracles
agreeing with $v_A$ on $A$. Summing over $|A|\le t$ gives the desired
polynomial. Hence degrees are subadditive under products. Reprogramming
an input to a fixed value substitutes constants for one group, so
neither reprogramming nor taking differences increases the degree.

\step{Query states and blocks}
Since $O_{\Hm}=\sum_{i,a}X_{i,a}(\Hm)\,O^{(a)}\cdot P_i$, each query is
linear in $X$. Here $O^{(a)}$ XORs $a$ into the output register. Applying
the polynomial method~\cite[Lemma~4.1]{beals} to a $t$-query state
and to each column of a $t$-query block gives
\[
  \ket{\psi(\Hm)}=\sum_u p_u(X(\Hm))\ket{u},\qquad
  V(\Hm)=\sum_{u,v}p_{uv}(X(\Hm))\ket{u}\bra{v}.
\]
The bases are fixed, so differences act coefficientwise. All these
polynomials have degree at most $t$. Summing the squared moduli of
the accepting amplitudes gives a probability of degree at most $2t$.

\begin{example}
Let $i\ne j$ and $m=X_{i,a}X_{j,b}$. We have
\begin{align*}
  (E_i m)(\Hm)&=\tfrac1N X_{j,b}(\Hm),\\
  (Q_i m)(\Hm)&=\bigl(X_{i,a}(\Hm)-\tfrac1N\bigr)X_{j,b}(\Hm),\\
  (\Delta_i^y m)(\Hm)&=\bigl(\ind[y=a]-X_{i,a}(\Hm)\bigr)X_{j,b}(\Hm),\\
  (\Delta_{ij}^y m)(\Hm)
    &=\bigl(\ind[y=a]-X_{i,a}(\Hm)\bigr)
      \bigl(\ind[y=b]-X_{j,b}(\Hm)\bigr).
\end{align*}
Thus $\Delta_i^y$ annihilates monomials missing input $i$, and
$\Delta_{ij}^y$ annihilates monomials missing either $i$ or $j$.
\end{example}

A reduced polynomial is affine in each group separately. Along the
line from the group's original values to its reprogrammed values, the change is therefore exactly the slope. 
This gives the derivative interpretation of the difference operators mentioned in \cref{sec:app-differences}.

\section{The progress measure through the lens of the compressed oracle}\label{sec:compressed-oracle}
In this section, we will see some high-level ideas of the progress measure in Zhandry's compressed oracle~\cite{zhandryrecord} framework.

\subsection{Counting collisions}\label{sec:count}

As in \cref{sec:main}, let
\(\Hm:[N]\to[N]\) be uniformly random.
Write \(g(\Hm)\) for the vector associated with oracle \(\Hm\), as in
\cref{sec:within}, and assume
\(\|g\|_{L^2}^2=\E_\Hm\|g(\Hm)\|^2=1\).
For example, at the start of block \(k\) we take
\(g(\Hm)=\ket{\psi_{k-1}(\Hm)}\), which is the starting state of the \(k\)-th block.

For each \(i\in[N]\), the
operator \(\mathsf{StdDecomp}_i\) swaps the blank \(\ket{\perp}\) and
the uniform superposition \(\ket{+}=N^{-1/2}\sum_z\ket z\) on register \(i\),
fixing their orthogonal complement. Since this swap is self-inverse,
applying it to every oracle register gives the compressed state
\[
 \ket{\Psi(g)}
  := \left[\left(\prod_{i\in[N]}\mathsf{StdDecomp}_i\right)\otimes I\right]
       \left(N^{-N/2}\sum_\Hm \ket{\Hm}\otimes g(\Hm)\right).
\]
Measuring the oracle registers gives a database \(D\). If register \(i\)
contains \(y\in[N]\), then \(D\) contains the entry \((i,y)\) and we
say that \(D\) specifies input \(i\). If register \(i\) is blank, we
write \(D(i)=\perp\). Let \(K=|D|\) count the entries in \(D\) and
\(\Cs(D)\) count the collisions. Each unordered pair of distinct inputs
with the same nonblank value counts as one collision, even if the
inputs also belong to other collisions. Thus
\[
 K=\#\{i:D(i)\ne\perp\},\qquad
 \Cs(D)=\#\{i<j:D(i)=D(j)\ne\perp\}.
\]

\begin{lemma}\label[lemma]{lem:pair-count}
The progress measure of \cref{def:progress} satisfies
\[
 \cD(g)=2N\,\E[\Cs(D)]+3\,\E[K(K-1)].
\]
In particular, if \(g\) is the state after \(t\) queries, then
\[
  0\le\frac{\cD(g)}{2N}-\E[\Cs(D)]
     \le\frac{3t(t-1)}{2N}.
\]
\end{lemma}

\begin{proof}
Recall the averaging and centering operators \(E_i\) and \(Q_i\)
from \cref{subsec:degree}.
In the original oracle representation, averaging over \(\Hm(i)\)
corresponds to the projection \((\ket{+}\bra{+})_i\).
Since \(\mathsf{StdDecomp}_i\) swaps \(\ket{+}\) and \(\ket{\perp}\),
this projection becomes \((\ket{\perp}\bra{\perp})_i\) under the change of basis.
Thus, in the compressed oracle representation, \(E_i\) projects onto
the subspace where register \(i\) is blank and \(Q_i=I-E_i\) projects
onto the subspace where it is nonblank.
In particular,
\[
    \|Q_i g\|_{L^2}^2
    =\Pr[D(i)\ne\perp],
    \qquad
    \|Q_iQ_jg\|_{L^2}^2
    =\Pr[D(i)\ne\perp,\ D(j)\ne\perp].
\]

\step{The contribution of a fixed pair}
Fix distinct \(i,j\) and set \(h=Q_iQ_jg\). The second-order difference
annihilates every component missing either input, so
\(\Delta_{ij}^y g=\Delta_{ij}^y h\).
Fix the other oracle values and write \(h(a,b)\) for \(h(\Hm)\)
when \(\Hm(i)=a\) and \(\Hm(j)=b\). Then
\[
 (\Delta_{ij}^y g)(\Hm)=h(y,y)-h(y,b)-h(a,y)+h(a,b).
\]
Every cross term in the squared norm has mean zero. Indeed, one of
\(a,b\) occurs in just one factor, and \(h\) is centered in that
coordinate. The last three terms each use two independent uniform
values. Averaging over the whole table and \(y\) gives
\[
 \E_{\Hm,y}\|(\Delta_{ij}^y g)(\Hm)\|^2
   =3\|h\|_{L^2}^2+\E_{\Hm,y}\|h(\Hm^{(i,y),(j,y)})\|^2 .
\]

\step{Reading the two terms as probabilities}
On the original value space, the bra for a nonblank outcome \(u\)
after the swap is \(\bra u-N^{-1/2}\bra{+}\). It subtracts the mean
over the old value. Applying it at both inputs and summing over the
other outcomes gives, for \(u,v\in[N]\),
\[
 \Pr[D(i)=u,D(j)=v]
   =\frac{1}{N^2}\E_{\Hm}\|h(\Hm^{(i,u),(j,v)})\|^2 .
\]
Summing over all \(u,v\) gives \(\|h\|_{L^2}^2\), the probability that
both inputs are specified in \(D\). Summing only over \(u=v\) gives \(1/N\)
times the diagonal term above. Thus the contribution of \((i,j)\) is
\[
 3\Pr[D(i)\ne\perp,\,D(j)\ne\perp]+N\Pr[D(i)=D(j)\ne\perp].
\]
Summing over ordered pairs proves the identity, since each collision
is counted twice.

For each component \(g_A\) from \cref{def:degree},
the set of specified inputs is exactly \(A\). Outside \(A\), the uniform
superposition becomes blank. Inside \(A\), centering makes the state
orthogonal to \(\ket{+}\).
A \(t\)-query state has degree at most \(t\), so \(K\le t\). This
gives the claimed error bound.
\end{proof}

Thus each unordered pair of specified inputs contributes \(6\) to
the count being averaged, plus \(2N\) if their values agree.
In particular, when \(t=o(\sqrt N)\),
\cref{lem:collision} and
\cref{lem:pair-count} imply that constant success probability requires
\(\E[\Cs(D)]=\Omega(1)\).

\subsection{Progress increase over a block}\label{sec:pair-transitions}

Suppose registers \(i\) and \(j\) both contain \(y\) after a block.
How many of the entries \((i,y)\) and \((j,y)\) were already in the database at the cut? 
If both were present, the collision already existed. 
If neither was present, the block created both entries. 
If exactly one was present, the block completed a match with an earlier entry. 
We call the weights of the last two transitions \(M_0\) and \(M_1\), respectively. 
We will show that \(M_0\) and \(M_1\) are closely related to \(\mathcal{W}, \mathcal{X}\).

Fix \(1\le k\le L\). As in \cref{sec:progress}, write \(V=V_k\), \(\ket\psi=\ket{\psi_{k-1}}\), and \(t=(k-1)b\). 
Let \(\ket{\Psi_\ell}\) denote the compressed state obtained by taking \(g(\Hm)=\ket{\psi_\ell(\Hm)}\) in \cref{sec:count}, and put \(\ket\Psi=\ket{\Psi_{k-1}}\).
Write \(\widetilde{V}\) for the block in the compressed oracle representation, so that \(\widetilde{V}\ket\Psi=\ket{\Psi_k}\).\footnote{We adopt the convention that an ordinary query acts trivially when the queried register is blank.}

\step{Testing for an entry}
For \(y\in[N]\), let \(\Pi_i^y=(\ket y\bra y)_i\) test whether register \(i\) contains \(y\). 
Its complement \(\bar\Pi_i^y=I-\Pi_i^y\) includes the blank and every other value. If \(D_\ell\) is the database obtained by measuring \(\ket{\Psi_\ell}\), then
\[
 \gamma_\ell^2:=\E[\Cs(D_\ell)]
   =\sum_{i<j,\,y}\|\Pi_i^y\Pi_j^y\ket{\Psi_\ell}\|^2.
\]
Imagine testing both registers for \(y\) before and after \(\widetilde{V}\).
Summing the joint probabilities of the two transitions over pairs and values gives
\begin{equation}\label{eq:pair-transitions}
 \begin{aligned}
 M_0&:=\sum_{i<j,\,y}
    \|\Pi_i^y\Pi_j^y \widetilde{V}\bar\Pi_i^y\bar\Pi_j^y\ket\Psi\|^2,\\
 M_1&:=\sum_{i\ne j,\,y}
    \|\Pi_i^y\Pi_j^y \widetilde{V}\bar\Pi_i^y\Pi_j^y\ket\Psi\|^2 .
 \end{aligned}
\end{equation}
Here \(M_0\) is the total weight of collisions for which the block creates both entries, and \(M_1\) is the corresponding weight when the block creates exactly one entry.

The following lemma shows how \(M_0\) and \(M_1\) bound the increase in \(\gamma\) over one block.

\begin{lemma}[Progress over one block]\label[lemma]{lem:pair-increment}
The square roots of the expected collision counts before and after block \(k\) satisfy
\[
 \gamma_k-\gamma_{k-1}\le\sqrt{M_0}+\sqrt{2M_1}.
\]
\end{lemma}

\begin{proof}
We decompose amplitudes before taking squared norms. 
For each \(i<j\) and \(y\), insert \(I=(\Pi_i^y+\bar\Pi_i^y (\Pi_j^y+\bar\Pi_j^y)\) before \(\widetilde{V}\).
This gives
\begin{align*}
 \Pi_i^y\Pi_j^y\ket{\Psi_k}
 &=\Pi_i^y\Pi_j^y \widetilde{V}\Pi_i^y\Pi_j^y\ket\Psi
       &&\text{(keep the collision)}\\
 &\quad+\Pi_i^y\Pi_j^y \widetilde{V}\bar\Pi_i^y\bar\Pi_j^y\ket\Psi
       &&\text{(create both entries)}\\
 &\quad+\Pi_i^y\Pi_j^y \widetilde{V}\bar\Pi_i^y\Pi_j^y\ket\Psi
       &&\text{(create the entry \((i,y)\))}\\
 &\quad+\Pi_i^y\Pi_j^y \widetilde{V}\Pi_i^y\bar\Pi_j^y\ket\Psi
       &&\text{(create the entry \((j,y)\)).}
\end{align*}
Take the norm of the array indexed by \(i<j\) and \(y\).
The first term has norm at most \(\gamma_{k-1}\), since the final
projection can only decrease the norm. The second has norm
\(\sqrt{M_0}\). The last two have squared norms summing to \(M_1\),
so their norms sum to at most \(\sqrt{2M_1}\) by Cauchy--Schwarz.
The triangle inequality gives the claim.
\end{proof}

\step{Comparison with the two block lemmas}
In \(\mathcal W\), both differences act on the block with its input
held fixed. In \(\mathcal X\), the prefix responds to setting \(j\)
to \(y\) and the block responds to setting \(i\) to the same value.
The next two lemmas give upper bounds on the transition weights in
\eqref{eq:pair-transitions}, relating \(M_0\) to \(\mathcal W\) and
\(M_1\) to \(\mathcal X\). The statements alone convey the intuition.
Readers can safely skip the joint proof, since the proof of
\cref{thm:main} does not rely on this comparison.

Write \(r=\min\{t,N\}\), so the incoming database has at most \(r\) entries.

\begin{lemma}[Creating both entries]\label[lemma]{lem:pair-within}
For an absolute constant \(C\),
\begin{equation}\label{eq:pair-comparison}
 M_0\le C\left(\frac{\mathcal W(V,\psi)}N+\frac{r}{N^2}\right).
\end{equation}
\end{lemma}

\begin{lemma}[Completing a match with an earlier entry]\label[lemma]{lem:pair-across}
For an absolute constant \(C\),
\begin{equation}\label{eq:pair-comparison-one}
 M_1\le C\,\frac{\mathcal X(V,\psi)+r}{N}.
\end{equation}
\end{lemma}

\begin{proof}[Proof of \cref{lem:pair-within,lem:pair-across}]
Fix \(i\ne j\) and \(y\). Write \(\widetilde{V}_i^{(y)},\widetilde{V}_j^{(y)},\widetilde{V}_{ij}^{(y)}\) for the versions of \(\widetilde{V}\) that supply \(y\) at the indicated
inputs and leave the corresponding registers untouched. 
Let
\[
 B=\widetilde{V}-\widetilde{V}_i^{(y)}-\widetilde{V}_j^{(y)}+\widetilde{V}_{ij}^{(y)},\qquad
 A=\widetilde{V}_j^{(y)}-\widetilde{V}_{ij}^{(y)},\qquad R=\widetilde{V}-\widetilde{V}_i^{(y)}=A+B .
\]
For a family of vectors indexed by ordered pairs and values, write
\(\|v\|_\Sigma^2=\sum_{i\ne j,\,y}\|v_{ijy}\|^2\).
We claim
\begin{equation}\label{eq:pair-responses}
 \|B\ket\Psi\|_\Sigma^2=N\mathcal W(V,\psi),\qquad
 \|A \Pi_j^y\ket\Psi\|_\Sigma^2\le\mathcal X(V,\psi).
\end{equation}
The first identity follows by decompression. The block difference is
\(\Delta_{ij}^y V\) on the same incoming state in all four terms, and
summing over \(y\) replaces the uniform average by \(N\) times that average.

For the second, let \(F_j=I-(\ket\perp\bra\perp)_j\) project onto the
subspace where register \(j\) is nonblank. In compressed coordinates the prefix difference
\(\Delta_j^y\ket\psi\) is
\[
 \left(\sqrt N\,(\ket\perp\bra y)_j-F_j\right)\ket\Psi .
\]
Indeed, \(F_j\) corresponds to centering in \(\Hm(j)\). By the formula
for the bra on register \(j\) in \cref{sec:count}, the first term takes this centered
coefficient at \(y\) and the second takes it at \(\Hm(j)\). Their means
cancel in the difference. The block difference in \(\mathcal X\) is
\(-A\), which acts trivially on register \(j\) since both blocks supply \(y\)
there. The blank and nonblank outputs stay orthogonal. Hence
\[
 \mathcal X(V,\psi)=\|A \Pi_j^y\ket\Psi\|_\Sigma^2+
                   \frac1N\|A F_j\ket\Psi\|_\Sigma^2 .
\]
The first term tests the block against the value in register \(j\).
The second requires only that register \(j\) be nonblank and tests
the block against an independent uniform value.

\step{When the entry \((i,y)\) is absent}
If \((i,y)\) is absent from \(D\), register \(i\) may be blank or
contain a different value. In compressed coordinates the projection
for the ordinary output \(y\)
is \(\widetilde\Pi_i^y=\mathsf{StdDecomp}_i\,\Pi_i^y\,\mathsf{StdDecomp}_i\).
Since \(\bra y_i\,\mathsf{StdDecomp}_i\,\ket y_i=1-1/N\),
\[
 \alpha:=\|\Pi_i^y(I-\widetilde\Pi_i^y)\|_{\mathrm{op}}
   =\|(I-\widetilde\Pi_i^y)\Pi_i^y\|_{\mathrm{op}}=\sqrt{2/N-1/N^2}.
\]
Forcing an output already equal to \(y\) changes nothing, and queries
preserve ordinary table labels. Thus \(\widetilde\Pi_i^y R=R\widetilde\Pi_i^y=0\).
The same holds for \(B\) at both \(i\) and \(j\). In particular,
\[
 \|\Pi_i^y\Pi_j^y Bv\|\le\alpha^2\|Bv\|,\qquad
 \|\Pi_i^y Rv\|\le\alpha\|Rv\|,\qquad
 \|B\Pi_j^y v\|\le4\alpha\|\Pi_j^y v\|,\qquad
 \|R\Pi_i^y v\|\le2\alpha\|\Pi_i^y v\|.
\]
Thus each of the entries \((i,y)\) and \((j,y)\) that is absent from
\(D\) contributes a factor \(\mathcal{O}(1/\sqrt N)\) in amplitude.
The third inequality holds also at \(i\). We used
\(\|B\|_{\mathrm{op}}\le4\) and \(\|R\|_{\mathrm{op}}\le2\). Moreover,
\(\|\Pi_j^y\ket\Psi\|_\Sigma^2=(N-1)\E K\le Nr\) by
\cref{sec:count}, and likewise for \(i\).

In \(M_0\), replace \(\widetilde{V}\) by \(B\) since a block that leaves either
register unchanged cannot make it contain \(y\) if it did not already.
Expand
\(\bar\Pi_i^y\bar\Pi_j^y=I-\Pi_i^y-\bar\Pi_i^y\Pi_j^y\). Counting both orders and using
\eqref{eq:pair-responses} gives
\[
 \sqrt{2M_0}\le\alpha^2\|B\bar\Pi_i^y\bar\Pi_j^y\ket\Psi\|_\Sigma
 \le\alpha^2\left(\sqrt{N\mathcal W(V,\psi)}+8\alpha\sqrt{Nr}\right).
\]
In \(M_1\), replace \(\widetilde{V}\) by \(R\) for the same reason at \(i\).
Expanding \(R\bar\Pi_i^y\Pi_j^y=A \Pi_j^y+B \Pi_j^y-R\Pi_i^y\Pi_j^y\) gives
\[
 \sqrt{M_1}\le\alpha\|R\bar\Pi_i^y\Pi_j^y\ket\Psi\|_\Sigma
 \le\alpha\left(\sqrt{\mathcal X(V,\psi)}+6\alpha\sqrt{Nr}\right).
\]
Squaring and using \(\alpha^2\le2/N\) gives \eqref{eq:pair-comparison}
and \eqref{eq:pair-comparison-one}.
\end{proof}

Combining \cref{lem:pair-within,lem:pair-across} with
\cref{lem:within} and
\cref{lem:across} gives
\[
 M_0=\Os\!\left(\frac{b^3 S}{N}\right),\qquad
 M_1=\Os\!\left(\frac{b^3 S+bSt}{N}\right).
\]
Substituting into \cref{lem:pair-increment} gives the compressed
oracle analogue of \cref{lem:increment},
\[
 \gamma_k-\gamma_{k-1}
 \le \sqrt{M_0}+\sqrt{2M_1}
 \le Cb\sqrt{\frac SN\left(b+\frac tb\right)} .
\]

\end{document}